\documentclass[sigconf,balance=false]{acmart}

\usepackage[linesnumbered,vlined,ruled]{algorithm2e}
\DontPrintSemicolon
\SetKwComment{note}{$\triangleright$ }{}
\SetFuncSty{textsc}
\SetCommentSty{textit}
\SetDataSty{texttt}
\SetKwInput{Initial}{Initial}
\SetKwInput{Parameter}{Param.}
\SetKwInput{Input}{Input}
\SetKwInput{Data}{Data}
\SetKwInput{Output}{Output}
\ResetInOut{Result}
\let\oldnl\nl\newcommand{\nonl}{\renewcommand{\nl}{\let\nl\oldnl}}\SetKw{KwAnd}{and} \SetKw{KwOr}{or}
\SetKw{KwXor}{xor}
\SetKw{KwNot}{not}
\SetKw{Parallel}{parallel}
\SetKw{Return}{return}
\SetKw{Break}{break}

\usepackage{xspace}
\usepackage{booktabs}
\usepackage{multirow}
\usepackage{graphicx}
\usepackage{thmtools}
\usepackage{cleveref}
\usepackage{hyperref}
\usepackage{subfig}
\usepackage{enumitem}

\usepackage{tikz}
\usetikzlibrary{arrows.meta,positioning,fit,shapes.geometric,calc}

\newcommand{\alg}{\textsc{ShadowNet}\xspace}
\newcommand{\alger}{\textsc{ShadowNet-ER}\xspace}

\DeclareMathOperator{\round}{round}

\newcommand{\WeightFunc}{\omega}
\newcommand{\WindowLen}{\tau}

\newcommand{\RegimeCount}{R}
\newcommand{\WindowCount}{K}
\newcommand{\UniqueTimeCount}{T_u}
\newcommand{\VertexSet}{\mathcal{V}}
\newcommand{\Vseen}{\mathcal{V}_{\text{seen}}}
\newcommand{\Vsyn}{\mathcal{V}_{\text{syn}}}
\newcommand{\Vnew}{\mathcal{V}_{\text{new}}}
\newcommand{\Mech}{\mathcal{M}}
\newcommand{\NormalDist}{\mathcal{N}}
\newcommand{\UniformDist}{\mathcal{U}}
\newcommand{\BirthQueue}{\mathcal{Q}_B}
\newcommand{\RealSet}{\mathbb{R}}
\newcommand{\RealPos}{\mathbb{R}^+}
\newcommand{\NatSet}{\mathbb{N}}
\newcommand{\NatZero}{\mathbb{N}_0}
\newcommand{\ThetaVec}{\mathbf{\Theta}}
\newcommand{\nVec}{\mathbf{n}}
\newcommand{\xVec}{\mathbf{x}}
\newcommand{\ZVec}{\mathbf{Z}}
\newcommand{\pVec}{\mathbf{p}}
\newcommand{\ZeroVec}{\mathbf{0}}
\newcommand{\IdentityMat}{\mathbf{I}}
\newcommand{\RegimeMap}{\Phi}
\newcommand{\CyclePeriod}{T_{\text{cycle}}}
\newcommand{\BirthCount}{\beta}
\newcommand{\Births}{B}
\newcommand{\VolCount}{\nu}
\newcommand{\DecayFactor}{\gamma}
\newcommand{\DecayRate}{\kappa}
\newcommand{\HalfLife}{h_\ell}
\newcommand{\NoiseScale}{\sigma}
\newcommand{\DPEps}{\varepsilon}
\newcommand{\DPDel}{\delta}
\newcommand{\PAExp}{\alpha}
\newcommand{\PAOffset}{c}
\newcommand{\EtaAdj}{\eta}
\newcommand{\EffSens}{\Delta_{\mathrm{eff}}}
\newcommand{\GroupSens}{\Delta_2^{(\EtaAdj)}}
\newcommand{\SegDur}{\Delta_{\text{seg}}}
\newcommand{\SegCount}{n_{\text{seg}}}
\newcommand{\ProbSym}{\Pr}
\newcommand{\ExpectSym}{\mathbb{E}}
\newcommand{\KSstat}{D}
\newcommand{\Ltwo}{\ell_2}
\newcommand{\DegreeSym}{d}
\newcommand{\CDFreal}{F_r}
\newcommand{\CDFsyn}{F_s}

\newcommand{\BurstCoeff}{\mathcal B}
\newcommand{\IETMeanMu}{\mu_\tau}
\newcommand{\IETStd}{\sigma_\tau}

\newcommand{\Exp}[1]{\exp\!\left(#1\right)}

\crefname{appendix}{appendix}{appendices}
\Crefname{appendix}{Appendix}{Appendices}

\begin{document}

\title[ShadowNet: Streaming Differentially Private Temporal Network Generation]{ShadowNet: Streaming Differentially Private\texorpdfstring{\\}{ }Temporal Network Generation}

\author{Lutz Oettershagen}
\email{lutz.oettershagen@liverpool.ac.uk}
\orcid{0000-0002-2526-8762}
\affiliation{\institution{University of Liverpool}
\city{Liverpool}
\country{UK}
}

\renewcommand{\shortauthors}{Lutz Oettershagen}

\begin{abstract}
Temporal interaction networks in domains like online communication and financial transactions often arrive as unbounded streams of time-stamped events. While real-time access is critical for analytics, releasing raw streams raises privacy concerns. A common workaround is to use data-driven temporal network generators to produce synthetic streams as surrogates. However, existing temporal network generators typically require offline training and offer no formal privacy guarantees for continual release. In this work, we present \alg, a streaming framework for differentially private temporal network generation. \alg decouples privacy from synthesis: a private learner maintains fading-memory statistics, while a public generator produces synthetic streams via post-processing. Joint accounting for decayed activity, event volume, and first appearances yields a horizon-independent event-level differential privacy guarantee: every finite release prefix satisfies the same bound with a fixed noise scale, which also implies privacy of the full countably infinite transcript. Evaluation on networks with up to 646M interactions shows \alg preserves first-order structural and temporal properties with high throughput under strict privacy guarantees, where several baselines fail to scale.
\end{abstract}



\copyrightyear{2027}
\acmYear{2027}
\setcopyright{cc}
\setcctype{by}
\acmConference[KDD '27]{Proceedings of the 33rd ACM SIGKDD Conference on Knowledge Discovery and Data Mining V.1}{August 01--05, 2027}{San Jose, CA, USA}
\acmBooktitle{Proceedings of the 33rd ACM SIGKDD Conference on Knowledge Discovery and Data Mining V.1 (KDD '27), August 01--05, 2027, San Jose, CA, USA}
\acmDOI{10.1145/3862868.3871137}
\acmISBN{979-8-4007-3134-1/2027/08}

\maketitle

\section{Introduction}

Temporal networks are a data representation for interaction logs, modeling systems as continuous sequences of time-stamped events between entities~\cite{holme2012temporal,holme2019map,gionis2024mining,oettershagen2022library}. Unlike static graphs, temporal networks preserve the precise timing and chronological order of interactions, enabling the detection of causal patterns and temporal trends that aggregated views inevitably miss~\cite{kazemi2020representation,oettershagen2023hindex,oettershagen2022walk}. Consequently, the analysis of large-scale continuous temporal interaction networks is central to modern systems, from monitoring financial transaction flows~\cite{weber2019anti} to managing real-time social media dynamics~\cite{kumar2019predicting} and securing computer networks against intrusions~\cite{bhatia2020midas}. In these domains, data is not a static artifact but often an unbounded, non-stationary stream where topological structures and temporal intensities evolve over time.
However, utilizing this data presents a fundamental dilemma. On one hand, tasks like anomaly detection, dashboarding, and system stress testing need timely access to fine-grained temporal data. On the other hand, strict privacy regulations, such as GDPR~\cite{voigt2017eu} and CPRA~\cite{determann2020california}, and security protocols often prohibit the exposure of raw user identifiers or interaction logs to third-party analysts, cloud-based ML pipelines, or external tools~\cite{beigi2020survey}.

To resolve this, we propose a streaming algorithm that observes the raw, sensitive temporal network stream and simultaneously emits a parallel synthetic surrogate \emph{shadow stream}.
Such a streaming approach faces several hard challenges (C1-C3):
\begin{enumerate}
\item[\textbf{C1.}] \textbf{Statistical Fidelity:}
It must accurately mirror key first-order structural and temporal properties of the real stream, e.g., volume, degree and activity distributions, circadian rhythms, bursty inter-event times, and temporal regimes.
\item[\textbf{C2.}] \textbf{Differential Privacy:} It must provide formal privacy protection for
individual interactions while allowing useful aggregate temporal and
structural patterns to be released.
\item[\textbf{C3.}] \textbf{Streaming Efficiency:} It must keep up with the potentially unbounded incoming data stream to generate the shadow stream without too much delay or lag.
\end{enumerate}

Existing approaches for temporal network generation mainly focus on C1 but fail to meet the remaining concurrent challenges. Deep generative models for temporal networks such as TIGGER~\cite{gupta2022tigger}, TG-GAN~\cite{zhang2020tg}, or DG-Gen~\cite{hosseini2025deep} require offline training on static snapshots, making them incapable of handling infinite streams or concept drift (i.e., violating C3).
While point process models (e.g., Hawkes processes) handle continuous time, standard formulations do not scale with the number of nodes, also rendering them intractable for high-throughput systems processing millions of events per second~\cite{perez2025simhawnet,Soliman2022}.
Importantly, all these approaches do not consider the second challenge of differential privacy (C2).

On the other hand, existing differentially private graph generators,
e.g.,~\cite{nguyen2015differentially,yuan2023privgraph,chen2014der,wang2013preserving,privdpr}, primarily target static graph release.
When adapted independently to disjoint temporal windows, event-level
mechanisms can retain their privacy guarantee through parallel
composition and therefore do not inherently violate C2. However,
their window-independent reconstruction and lack of an explicit
temporal model limit fine-grained temporal fidelity in our setting.

Developing a streaming generative framework that considers all three challenges C1-C3 presents unique algorithmic challenges as the model must learn from massive data volumes to capture subtle patterns, yet constantly discard old data to adapt to non-stationary behavior.
Moreover, interaction networks exhibit dynamics at conflicting scales: stable daily/weekly periodicities (macro-dynamics) vs.~chaotic, sub-second burstiness (micro-dynamics).
Finally, to keep up with an unbounded stream, the system must process incoming events and generate outgoing events highly efficiently and without retaining the event history.

In this paper, we introduce \alg, a streaming generative framework
for learning from non-stationary temporal network streams and
producing a privacy-preserving synthetic shadow stream. \alg
separates a trusted Private Learner, which incrementally updates a
compact representation of the incoming stream, from a Public
Generator, which synthesizes temporal interactions from sanitized
statistics. This design supports ongoing generation as the stream
evolves without requiring offline retraining on the complete stream
history.

\smallskip
\textbf{Our {contributions} are summarized as follows:}\vspace{-1mm}
\begin{itemize}
	\item We introduce \alg, a modular framework that separates a trusted private learner from an untrusted public generator: the learner releases DP-noised fading-memory statistics, and the generator synthesizes temporal edges by post-processing these releases.
	\item Building on private decayed sums~\cite{bolot2013decayed}, we jointly bound regime, volume, and shifted-birth sensitivity. We prove that every finite release prefix of \alg satisfies the same
	$(\DPEps,\DPDel)$ guarantee with a fixed Gaussian noise scale, independent of prefix length, which also implies
	$(\DPEps,\DPDel)$-DP for the full countably infinite transcript.
	\item We evaluate \alg on four real-world temporal networks, 	comparing against non-private temporal generators and adapted static DP graph generators.
The results show that \alg{} is the only evaluated method combining continual-release event-level DP and scalability to 646M events  with strong temporal fidelity.
\end{itemize}

\section{Related Work}

Differentially private (DP) graph generation has been studied in the static setting, where the goal is to release a sanitized synthetic graph from a private adjacency structure, see~\cite{survey2023privategraph} for an overview. A prominent direction perturbs edges and then retains a subset of noisy edges to achieve scalability, such as the Top-$m$ Filter (TmF), which runs in time linear in the number of edges but can distort global structure as privacy budgets tighten~\cite{nguyen2015differentially}. DER~\cite{chen2014der} improves utility by exploiting structural regularities through hierarchical decompositions of the adjacency matrix and reconstructs graphs by privately identifying dense regions. Another approach moves to a model space: structural inference fits a hierarchical random graph (HRG) under DP via sampling in the model space~\cite{xiao2014structural}. More recently, PrivGraph~\cite{yuan2023privgraph}~uses community-aware synthesis by privately identifying communities and separately reconstructing intra- and inter-community structure.
PrivDPR~\cite{privdpr} proposes a node-level differentially private graph synthesis framework based on deep PageRank, where privacy is enforced by perturbing gradients of node embeddings during training.
EPGDiff~\cite{zhang2025differentially} introduces an edge-level differentially private graph diffusion model trained with DP-SGD, augmented by homophily-aware denoising and degree-based calibration to improve utility for static graphs. However, its diffusion process and dense edge modeling limit scalability to small graphs.
These static methods are effective when the release is a conventional static graph and they generally assume batch access to the snapshot graph; hence, they do not directly address perpetual release from an unbounded stream~\cite{survey2023privategraph}.

In parallel, there is a line of work on \emph{graph analytics} under sliding-window privacy (often phrased as $w$-event privacy), where the goal is to answer queries over the most recent window of updates; Upadhyay et al.\ formalize DP analysis on graph streams in the sliding-window model and develop mechanisms for privately answering graph queries over evolving updates~\cite{upadhyay2021graphstreams}. More broadly, work on DP dynamic graph algorithms under continual observation formalizes event- and user-level privacy for evolving graphs and develops continual-release algorithms for core graph problems~\cite{fichtenberger2021continual}. Very recent results push this further to fully dynamic updates (insertions and deletions) under continual release, clarifying which guarantees and error bounds are achievable in the most challenging dynamic setting~\cite{raskhodnikova2025fullydynamic}.
PSGraph~\cite{yuan2024psgraph} synthesizes streams of graph snapshots using community dynamics and adaptive budget allocation under $w$-event edge privacy. THePUff~\cite{he2025thepuff} uses privacy perturbation and adversarial training to synthesize finite temporal heterogeneous graphs. PrivSyn~\cite{zhang2021privsyn} similarly synthesizes data from private statistics in the static tabular setting.

\alg targets a complementary point in this design space: continuous-time temporal interaction networks represented as an unbounded event stream, where preserving fine-grained timing is central~\cite{holme2012temporal,oettershagen2025ties}. Rather than repeatedly reconstructing snapshot graphs or answering a fixed family of queries, \alg maintains compact, DP-noised sufficient statistics and uses a public generator to synthesize events via post-processing, with no access to raw edges or identities. This aligns \alg with the broader continual-observation literature, where privacy loss must remain controlled over indefinite horizons~\cite{dwork2010differential}.
Finally, \alg's decay-based accounting builds on private decayed sums under continual observation~\cite{bolot2013decayed}, extending the principle to joint release of a heterogeneous statistic vector that drives synthetic temporal network generation.

\section{Preliminaries}
\label{sec:preliminaries}

\noindent
\textbf{Temporal Networks.}
Let $\VertexSet$ be a finite set of vertices. We define a temporal
network stream as a finite or countably infinite sequence
$
S = (e_i)_{i\in I},
$
where $I=\{1,\ldots,M\}$ for a finite stream or $I=\mathbb{N}$
for an unbounded stream\footnote{For readability, we may use set notation for event sequences; these are understood as multisets of event occurrences, so duplicates are preserved and cardinalities count multiplicity.}. Each event
$e_i=(u_i,v_i,t_i)$ represents an undirected interaction between
$u_i,v_i\in\VertexSet$ at time $t_i\in\RealPos$, and the events arrive
in chronological order, such that $t_i\leq t_{i+1}$. Events with equal
timestamps are ordered arbitrarily. Distinct sequence entries may
contain the same triple $(u,v,t)$ and are treated as distinct event
occurrences. However, we assume local finiteness: every bounded
time interval contains only finitely many event occurrences. The length $M$ of a stream may be unknown in
advance.
Throughout the paper, we use the terms \emph{event} and \emph{edge},
as well as \emph{event stream} and \emph{temporal network stream},
interchangeably.\looseness=-1

\noindent
\textbf{Differential Privacy.} We utilize the framework of \emph{differential privacy (DP)}~\cite{dwork2014algorithmic} to provide formal privacy guarantees for our temporal network generator. We define privacy over individual \emph{interactions}: DP ensures that the presence or absence of any single time-stamped event $e^\star=(u, v, t)$ has only a negligible impact on the generated shadow stream. We formalize this notion as follows:

\begin{definition}\label{def:neighborhood}
	Two event streams $S$ and $S'$ are \emph{neighboring}, denoted
	$S\sim S'$, if one can be obtained from the other by inserting or
	deleting exactly one event occurrence while preserving the relative
	order of all remaining events.
\end{definition}

We can now define the event-level differential privacy property for temporal network streams.
\begin{definition}[Event-level DP under continual release]
	\label{def:dp-prefix}
	Let $\Mech$ be a randomized mechanism that, given an event stream $S$,
	releases a sanitized snapshot $\tilde{\ThetaVec}_k\in\mathcal{Y}$ at
	the end of each window $w_k$, for $k\geq 1$. For any finite horizon
	$\WindowCount\in\NatSet$, write
	\[
	\Mech_{\leq\WindowCount}(S)
	=
	(\tilde{\ThetaVec}_1,\ldots,
	\tilde{\ThetaVec}_{\WindowCount})
	\in\mathcal{Y}^{\WindowCount}
	\]
	for the length-$\WindowCount$ prefix of the released transcript.
	For $\DPEps\geq0$ and $\DPDel\in[0,1)$, $\Mech$ satisfies
	$(\DPEps,\DPDel)$-\emph{event-level differential privacy under
		continual release} if, for every $\WindowCount\in\NatSet$, all
	neighboring streams $S\sim S'$, and every measurable set
	$\mathcal{O}\subseteq\mathcal{Y}^{\WindowCount}$,
	\[
	\ProbSym[\Mech_{\leq\WindowCount}(S)\in\mathcal{O}]
	\leq
	\Exp{\DPEps}
	\ProbSym[\Mech_{\leq\WindowCount}(S')\in\mathcal{O}]
	+
	\DPDel.
	\]
\end{definition}
We focus on event-level DP, the standard choice for
continual-release streaming mechanisms~\cite{dwork2010differential,upadhyay2021graphstreams}.
Independent event-level mechanisms applied to disjoint windows may use
parallel composition because each event affects only one window. In
\alg, however, the fading-memory state carries an event's influence
across later releases. Rather than splitting the privacy budget over
time, we bound the sensitivity of the complete finite-prefix
transcript. Thus every finite release prefix satisfies the same
$(\DPEps,\DPDel)$ guarantee using a fixed noise scale independent of
the prefix length.
The uniform bound also implies
$(\DPEps,\DPDel)$-DP for the full countably infinite transcript; the
formal extension is proved in \Cref{thm:prefix-to-infinite}.

\smallskip
\noindent
\textbf{Problem Formulation}
We can now formally state the problem definition reflecting the challenges C1--C3.

\noindent
\textbf{Input.} A temporal network stream $S = ((u_i, v_i, t_i))_{i=1}^{M}$, where $u_i, v_i \in \VertexSet$ are nodes and $t_i \in \RealPos$ is the timestamp of the $i$-th interaction. The stream arrives in temporal order with $t_i \leq t_{i+1}$.

\noindent
\textbf{Output.} A synthetic temporal network $\tilde{S} = ((\tilde{u}_j, \tilde{v}_j, \tilde{t}_j))_{j=1}^{\tilde{M}}$ that
\begin{enumerate}
\item preserves key first-order structural and temporal properties (e.g., size, degree distribution, circadian rhythms),
\item satisfies $(\DPEps, \DPDel)$-differential privacy with respect to individual edges, and
\item supports single-pass, windowed generation without retaining the complete event history.
\end{enumerate}

\section{\alg Model and Architecture}

\begin{figure}[t]
\centering
\begin{tikzpicture}[
	font=\small,
	>=Latex,
	box/.style={draw, rounded corners=2pt, align=center, inner sep=5pt},
	arrow/.style={->, line width=0.7pt},
	]

	\node[box, minimum width=36mm] (raw)
	{Raw event stream\\$e=(u,v,t)$};

	\node[box, below=8mm of raw, minimum width=46mm] (pl)
	{\textbf{Private Learner (trusted)}\\
		Regime map: $\RegimeMap(t)\in\{1.. \RegimeCount\}$\\
		Per-window stats: $x_k,\BirthCount_k,\VolCount_k$\\
		Fading memory: $n_k \leftarrow \DecayFactor n_{k-1}+x_k$\\
		DP release $\tilde{\ThetaVec}_k$
	};

	\node[box, below=12mm of pl, minimum width=46mm] (pg)
	{\textbf{Public Generator (untrusted)}\\
		Volume \& time allocation\\
		Population growth (births)\\
		PA edge formation
	};

	\node[box, below=8mm of pg, minimum width=36mm] (syn)
	{Shadow stream\\$\tilde e=(\tilde u,\tilde v,\tilde t)$};

	\draw[arrow] (raw) -- node[right, font=\scriptsize] {process $w_k=[(k-1)\WindowLen,\ k\WindowLen )$} (pl);

	\draw[arrow] (pl) -- (pg);

	\path (pl.south) -- (pg.north) coordinate[pos=0.55] (b);
	\draw[dashed, line width=0.8pt]
	([xshift=-23mm]b) -- ([xshift=23mm]b);

	\node[font=\scriptsize, anchor=west] at ([xshift=-23mm,yshift=1.2mm]b)
	{privacy boundary};

	\node[font=\small, anchor=west] at ([xshift=0mm,yshift=3mm]b)
	{$\tilde{\ThetaVec}_k$};

	\draw[arrow] (pg) -- node[right, font=\scriptsize] {append new edges} (syn);

\end{tikzpicture}
\caption{\alg processes the raw event stream in fixed-duration windows. After window $w_k$ closes, the trusted Private Learner releases the DP-noised snapshot $\tilde{\ThetaVec}_k$, and the Public Generator uses it to synthesize the event batch $\tilde{S}_k$ associated with that completed window.}
\label{fig:shadownet_overview}\vspace{-3mm}
\end{figure}
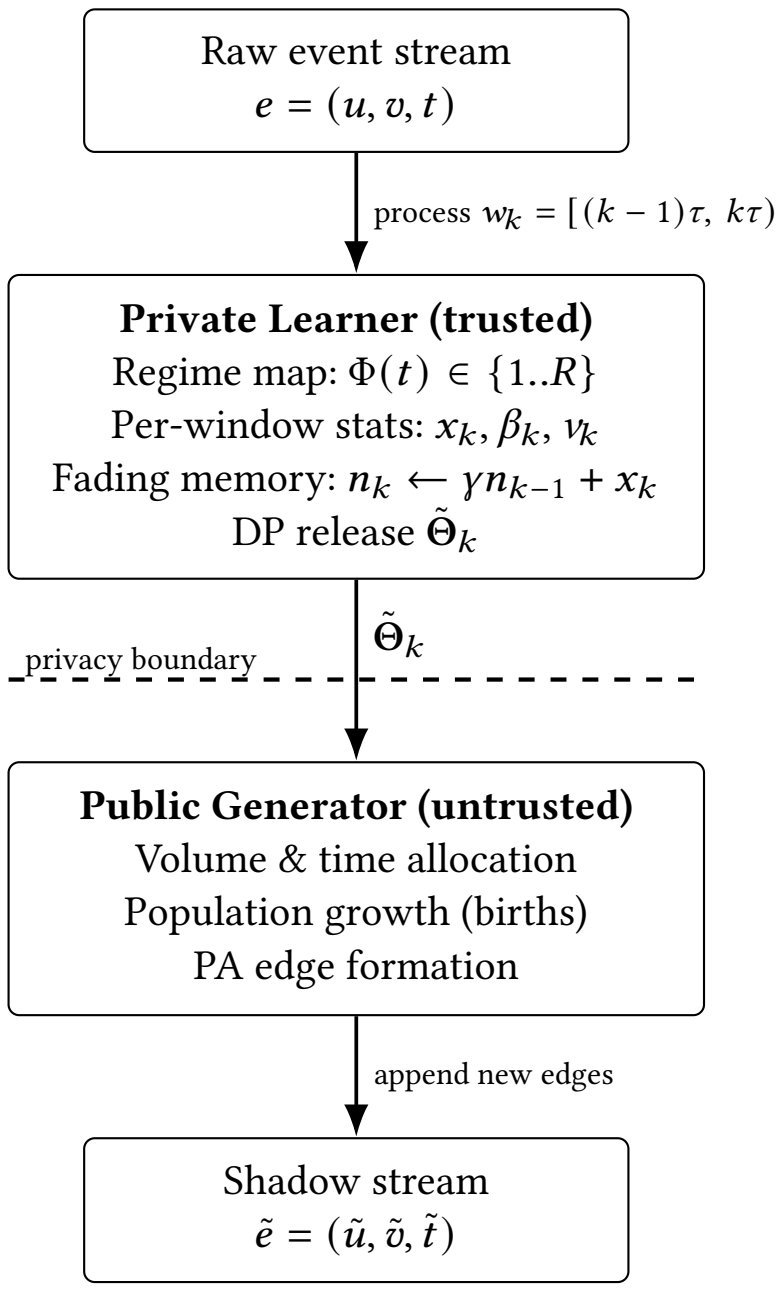

\alg is organized as a single-pass streaming pipeline that transforms raw, sensitive interaction data into a privacy-preserving synthetic stream.
To handle unbounded data and evolving dynamics, the system processes the incoming stream through a sequence of discrete time windows $\{w_k\}_{k \geq 1}$, each of duration $\WindowLen\in \NatSet$. \Cref{fig:shadownet_overview} shows an overview.
This pipeline consists of two primary stages:

\begin{enumerate}
\item \textbf{Private Learner:} For each window $w_k$, the Private Learner aggregates raw events into a compact state vector $\ThetaVec_k$.
It applies a fading-memory mechanism to decay the influence of historical data and injects calibrated noise to release a sanitized snapshot $\tilde{\ThetaVec}_k$.
\item \textbf{Public Generator:} After window $w_k$ closes, the Public Generator consumes $\tilde{\ThetaVec}_k$ and synthesizes the event batch $\tilde{S}_k$ associated with that completed window.
\end{enumerate}

\subsection{Private Learner}
The Private Learner (PL) acts as the trusted data curator within the \alg architecture. Its role is to observe the sensitive interaction stream $S$ and produce a sequence of sanitized snapshots $\{\tilde{\ThetaVec}_k\}$ that serve as the sufficient statistics for the generator. The PL has  access to raw user identifiers and precise timestamps and is responsible for the following privacy-critical operations:

\begin{enumerate}
\item \textbf{Privacy-Preserving Aggregation:} The PL transforms the incoming temporal edges $(u, v, t)$ of the current window $w_k$ into aggregate counts that do not reveal individual identities. This includes mapping timestamps to discrete regimes and tracking the number of new node appearances and total number of temporal edges in $w_k$.

\item \textbf{Fading-Memory State Management:} To handle infinite streams and bound the privacy budget, the PL maintains a \emph{decaying state}. By applying a factor $\DecayFactor\in (0,1)$ to maintained statistics, the PL ensures that the influence of any single historical interaction on the current model state diminishes geometrically.

\item \textbf{Sanitization via Noise Injection:} At the boundary of each window $w_k$, the PL implements the randomized mechanism $\Mech$ by injecting calibrated Gaussian noise $\NormalDist(0, \NoiseScale^2 \IdentityMat)$ into the state vector $\ThetaVec_k$ resulting in the noisy snapshots $\tilde{\ThetaVec}_k$.
\end{enumerate}

By releasing only the noisy snapshots $\tilde{\ThetaVec}_k$, the PL establishes a formal privacy boundary. According to the \emph{post-processing property} of differential privacy~\cite{dwork2014algorithmic}, any subsequent operations performed by the Public Generator (PG), which never sees the raw IDs or the unnoised counts, automatically inherit the $(\DPEps, \DPDel)$-DP guarantees provided by the PL. Therefore, the architecture achieves a clean separation between PL and PG. The former protects aggregate statistics (edge counts, birth counts, temporal distribution) via DP, while the generator implements structural formation that operates entirely on these sanitized aggregates. Importantly, DP noise affects \emph{volume} (how many edges) and \emph{timing} (when edges occur), but not the generative mechanism itself. This separation enables the use of different structural models like preferential attachment or a simple ER model.\looseness=-1

\paragraph{State Aggregation}
As described above, for each window $w_k$, the PL maintains a state vector $\ThetaVec_k \in (\RealSet^\RegimeCount \times \NatZero \times \NatZero)$ defined as
\begin{equation}
\ThetaVec_k = \left[ \nVec_k, \BirthCount_k, \VolCount_k \right].
\end{equation}
In the following, we describe the components.

\paragraph{Fading-memory regime accumulator ($\nVec_k \in \RealSet^\RegimeCount$).}
To capture multi-scale temporal periodicities (e.g., circadian rhythms) without relying on sensitive user metadata, we map the continuous timestamp space into discrete \textit{regimes}. Let $\CyclePeriod$ denote the system's periodicity (e.g., 168 hours for a weekly cycle) and $\RegimeCount\in\NatSet$ the resolution of the abstraction. We define a regime mapping function $\RegimeMap: \RealPos \rightarrow \{1, \dots, \RegimeCount\}$
\begin{equation}
\RegimeMap(t) = \left\lfloor \frac{t \pmod{\CyclePeriod}}{\CyclePeriod / \RegimeCount} \right\rfloor + 1
\end{equation}
This mapping projects linear time onto a cyclic domain, allowing the learner to aggregate interaction densities based on relative temporal position (e.g., hour of the week) rather than absolute time.

Within each window, the PL first computes a raw histogram of activity. Each component $(\xVec_k)_r$ counts the number of interactions occurring within the current window that fall into regime $r \in \{1, \dots, \RegimeCount\}$
\begin{equation}
(\xVec_k)_r = \big|\{(u,v,t) \in S_k : \RegimeMap(t)=r\}\big|.
\end{equation}

To provide the generator with historical context without exhausting the privacy budget, the PL maintains a decayed accumulator.
We control the fading memory through a half-life parameter $\HalfLife\in\RealSet$, which specifies the time after which any event's contribution is reduced by 50\%. This balances capturing long-term patterns (e.g., weekly cycles) against adapting to non-stationary dynamics. The decay rate is then $\DecayRate = \ln(2)/\HalfLife$.
Given window duration $\WindowLen$ and finite half-life $\HalfLife>0$, the per-window decay factor is $\DecayFactor = \Exp{-\DecayRate \WindowLen} \in (0, 1)$.
The state is then updated as
\begin{equation}
\label{eq:fading-regime}
\nVec_k = \DecayFactor \nVec_{k-1} + \xVec_k.
\end{equation}
The geometric discount ensures a finite sensitivity bound that is uniform over all release prefixes.

\paragraph{Births and total volume ($\BirthCount_k, \VolCount_k \in \NatZero$).}
Two critical scalar statistics are tracked to control the size of the synthetic network. The \emph{birth count} $\BirthCount_k$ represents population growth (the number of nodes appearing for the first time), while the \emph{total volume} $\VolCount_k$ represents network intensity (the total count of edges). Let $\Vseen$ be the set of observed nodes in all windows up to $w_{k-1}$. Then:
\begin{align}
\BirthCount_k = \big|\{u : u \in \text{endpoints}(S_k), u \notin \Vseen\}\big|, \text{ and }
\VolCount_k = |S_k|.
\end{align}
Unlike the regime accumulator, $\BirthCount_k$ and $\VolCount_k$ are \emph{window-local} statistics; they are reset after each release to ensure that the generator reflects the instantaneous growth and volume of the current stream window $w_k$.

\paragraph{Sanitization and DP Release}
After processing all edges of window $w_k$, the Private Learner transforms the raw state vector $\ThetaVec_k$ into a sanitized snapshot $\tilde{\ThetaVec}_k$ to be released to the Public Generator. This transformation is a randomized mechanism $\Mech$ that ensures $(\DPEps, \DPDel)$-DP by adding calibrated noise.

Let $\NoiseScale \in \RealPos$ be the noise scale determined by the privacy budget and the uniform prefix sensitivity bound (see \Cref{thm:privacy}).
The sanitized snapshot $\tilde{\ThetaVec}_k = [\tilde{\nVec}_k, \tilde{\BirthCount}_k, \tilde{\VolCount}_k]$ is generated as follows:

\begin{enumerate}
\item \textbf{Noised Regime Accumulator ($\tilde{\nVec}_k \in \RealSet^\RegimeCount$):} We add independent Gaussian noise to each coordinate of the faded regime vector:
\begin{equation}
	\tilde{\nVec}_k = \nVec_k + \ZVec_k, \quad \text{where } \ZVec_k \sim \NormalDist(0, \NoiseScale^2 \IdentityMat_\RegimeCount).
\end{equation}
The vector $\tilde{\nVec}_k$ serves as the noisy "shape" of the stream's temporal intensity, which the generator uses to allocate edges across regimes.

\item \textbf{Noised Births and Volume
	($\tilde{\BirthCount}_k,\tilde{\VolCount}_k\in\RealSet_{\ge 0}$):}
We add independent Gaussian noise:
\begin{align}
	\tilde{\BirthCount}_k&= \max\{0,\BirthCount_k + Z_{\BirthCount}\},& Z_{\BirthCount} &\sim \NormalDist(0,\NoiseScale^2), \\
	\tilde{\VolCount}_k	&= \max\{0,\VolCount_k + Z_{\VolCount}\},& Z_{\VolCount} &\sim \NormalDist(0,\NoiseScale^2).
\end{align}
The clamping is deterministic post-processing and therefore does
not affect the privacy guarantee.
\end{enumerate}

These sanitized values represent the sufficient statistics for the generative process.
By the \textit{post-processing property} of differential privacy, every finite synthetic prefix inherits the same $(\DPEps,\DPDel)$ guarantee. Since the full sanitized transcript is differentially private, the complete sequence of synthetic batches generated from it inherits the same guarantee.
\subsection{Public Generator}
The Public Generator uses the sanitized snapshots $\{\tilde{\ThetaVec}_k\}$ to generate the synthetic network.
The generator maintains a synthetic vertex set $\Vsyn$ and a structural model to emit edges $(u, v, t) \in \tilde{S}$.
By the post-processing property of DP, any structural mechanism operating on $\{\tilde{\ThetaVec}_k\}$ inherits the same privacy guarantee.

For each sanitized snapshot $\tilde{\ThetaVec}_k = [\tilde{\nVec}_k, \tilde{\BirthCount}_k, \tilde{\VolCount}_k]$ provided by PL for window $w_k$, the generator executes a three-stage synthesis protocol:

\begin{enumerate}
\item \textbf{Volume and Temporal Allocation:}
The generator determines the synthetic volume
$M=\max(0,\round(\tilde{\VolCount}_k))$.
These $M$ events are partitioned across the regime segments
intersecting the current window $w_k$, proportionally to their
nonnegative noised weights in $\tilde{\nVec}_k$.
For a segment of duration $\SegDur$ and allocated count $\SegCount$, the generator samples $\SegCount$ timestamps \emph{uniformly at random} from $\UniformDist(t_{\text{seg\_start}}, t_{\text{seg\_end}})$.
Conditional on the allocated segment counts, the sampled timestamps are distributed as the event times of a piecewise homogeneous Poisson process conditioned on those counts. This captures regime-level intensity variation but may smooth within-segment micro-burstiness.

\item \textbf{Population Growth and Birth Queue:}
The idealized generator instantiates $\Births' = \max(0, \round(\tilde{\BirthCount}_k))$ new synthetic nodes. These nodes are added to $\Vsyn$ and placed into a \emph{birth queue} $\BirthQueue$. The queue prioritizes newly created nodes for source selection while edges remain in the current window, after which the generator samples from the general population.

\item \textbf{Edge Formation:}
If $\BirthQueue$ is not empty, $\tilde{u}$ is dequeued to prioritize a newly created node as the source. Otherwise, $\tilde{u}$ is sampled \emph{uniformly} from the active synthetic population.
For edge formation, we can use different models:
\begin{itemize}
	\item To model heterogeneous degrees observed in many real-world networks~\cite{sosa2017social,mislove2007measurement}, the generator can use a \textit{Preferential Attachment} (PA) model~\cite{barabasi1999emergence}. For any synthetic node $u \in \Vsyn$ with current degree $\DegreeSym_u$, its attachment weight $\WeightFunc(u)$ is defined as:
	$\WeightFunc(u) = (\DegreeSym_u + \PAOffset)^\PAExp,$
	where $\PAExp \in \RealPos$ is the PA exponent and $\PAOffset \in \RealPos$ is an offset ensuring that newborn nodes have a non-zero probability of being selected.
	\item Additionally, we demonstrate modularity of our framework by replacing PA with an Erdős-Rényi~\cite{erdds1959random} variant in our experiments.
\end{itemize}

After each interaction, the degrees of $\tilde{u}$ and $\tilde{v}$ are updated.
\end{enumerate}

\Cref{alg:main,alg:private-learner,alg:public-generator} in the Appendix illustrate the idealized end-to-end \alg pipeline.

\subsection{Analysis}

We now analyze theoretical guarantees of \alg. The following theorem first establishes a uniform finite-prefix guarantee and then, through the extension proved in \Cref{thm:prefix-to-infinite}, a privacy guarantee for the full countably infinite transcript.
	\begin{theorem}
		\label{thm:privacy}
		Fix the public release schedule and regime mapping. Let $\DecayFactor\in[0,1)$, with $\DecayFactor=\Exp{-\DecayRate\WindowLen}$ for a positive finite half-life and $\DecayFactor=0$ for the memoryless update, and define
		$
		\EffSens^2
		=
		9+\frac{1}{1-\DecayFactor^2}.
		$
		At each window, add independent $\NormalDist(0,\NoiseScale^2)$
		noise to every released coordinate. For $\DPEps>0$ and $0<\DPDel<1$,
		a sufficient calibration is~\cite{balle2018improving}
		\begin{equation}\label{eq:analytic-gaussian}
			\Psi\!\left(\frac{\mu}{2}-\frac{\DPEps}{\mu}\right)
			-e^{\DPEps}\Psi\!\left(-\frac{\mu}{2}-\frac{\DPEps}{\mu}\right)
			\leq \DPDel,
		\end{equation}
		where $\mu=\EffSens/\NoiseScale$ and $\Psi$ is the standard normal CDF.
		Then \alg satisfies $(\DPEps,\DPDel)$-event-level differential privacy
		under continual release: for every $\WindowCount\in\NatSet$, the
		released prefix
		$
		(\tilde{\ThetaVec}_1,\ldots,\tilde{\ThetaVec}_{\WindowCount})
		$
		is $(\DPEps,\DPDel)$-DP. Moreover, the full countably infinite transcript
		$
		\Mech_\infty(S)
		=
		(\tilde{\ThetaVec}_1,\tilde{\ThetaVec}_2,\ldots)
		$
		is itself $(\DPEps,\DPDel)$-DP. Consequently, every finite synthetic
		prefix and the complete sequence of synthetic batches generated by the
		Public Generator inherit the same guarantee.
	\end{theorem}
	The fading-memory update makes each event's influence decay
	geometrically, yielding a sensitivity bound uniform over all finite
	release prefixes. The condition $\DecayFactor<1$ is necessary:
	without strict decay, the accumulator's sensitivity grows with the
	number of releases. The full countably infinite guarantee follows from
	the uniform finite-prefix result via \Cref{thm:prefix-to-infinite}.

While the generator introduces modeling randomness (e.g., via preferential attachment), the most direct utility impact of differential privacy is the deviation in edge volume. Because the number of synthetic edges is derived from the noised statistic $\tilde{\VolCount}_k$, the total edge count may differ from the original stream. The following theorem bounds this effect.

\begin{theorem}\label{thm:qual}
Let $\VolCount_k$ be the true edge count and $\tilde{\VolCount}_k = \VolCount_k + \NormalDist(0, \NoiseScale^2)$ be its noisy value. For a request of $M_k = \max(0, \operatorname{round}(\tilde{\VolCount}_k))$ edges, the expected deviation per window is bounded as:
\begin{equation}
	\ExpectSym[|M_k-\VolCount_k|] \le \NoiseScale\sqrt{\frac{2}{\pi}}+\frac{1}{2}.
\end{equation}
\end{theorem}

This bound on requested counts confirms that the expected volume error scales linearly with the noise level $\NoiseScale$, with only a minor additive constant from discretization. For emitted counts, add the expected number of unfilled requests.
Next, we analyze the time and space complexities over a stream prefix.

\begin{theorem}\label{thm:amortized-complexity}
	Over a prefix of $m$ ingested raw events spanning $\WindowCount$ windows, let
	$M=\sum_{k=1}^\WindowCount M_k$ and $\Births=\sum_{k=1}^\WindowCount \Births_k$
	denote the total requested synthetic edges and births,
	let $V_k$ denote the synthetic population size after window $k$, and
	let $V_{\max}=\max_{k\le K}V_k$.
	We assume the stream prefix is non-degenerate, i.e.,
	$\WindowCount = O(m)$, so that it contains $\Omega(1)$ events per window
	on average.
	With streaming output and an expected constant-time sampler, the expected running times satisfy
	\[
	T_{\text{learn}} = O\!\left(m + \WindowCount\RegimeCount\right),
	\qquad
	T_{\text{gen}} = O\!\left(\WindowCount\RegimeCount + (M+\Births)\right),
	\]
	and hence
	$
	T_{\text{total}} = O\!\left(m + \WindowCount\RegimeCount + (M+\Births)\right).
	$
	Peak memory is
	\[
	O\!\left(\RegimeCount + |\Vseen| + V_{\max}\right).
	\]
	Writing $\bar{T}=m/\WindowCount$ and $\bar{M}=M/\WindowCount$, the amortized costs satisfy
	\[
	\frac{T_{\text{learn}}}{m} = O\!\left(1+\frac{\RegimeCount}{\bar{T}}\right),
	\qquad
	\frac{T_{\text{gen}}}{M} = O\!\left(1+\frac{\RegimeCount}{\bar{M}}+\frac{\Births}{M}\right).
	\]
	Since $\sigma$ is constant, \Cref{thm:qual} gives
	$\mathbb{E}[M]=O(m+K)$, while the expected positive birth noise
	gives $\mathbb{E}[B]=O(m+K)$. Thus, for fixed $R$ and $K=O(m)$,
	$\mathbb{E}[T_{\mathrm{total}}]=O(m)$, corresponding to
	$O(1)$ expected amortized time per ingested event.
\end{theorem}

The trusted learner's exact seen-node set grows with the number of distinct input nodes.
\Cref{thm:multiw} extends the guarantee to streams differing by at most $\EtaAdj$ event insertions or deletions.

\section{Experiments}
We discuss and answer the following research questions:
\begin{enumerate}
\item[\textbf{Q1.}] \textbf{Statistical fidelity and systems realism:} How well does \alg preserve temporal and structural statistics?
\item[\textbf{Q2.}] \textbf{Parameter sensitivity:} How do the DP parameters $\DPEps$ and $\DPDel$, the release-window length $\WindowLen$, resolution $R$, and the decay half-life $\HalfLife$ affect \alg?

\item[\textbf{Q3.}] \textbf{Scalability:} How efficient is \alg in terms of running time, memory usage, and throughput?

\item[\textbf{Q4.}] \textbf{Ablation:} What are the contributions of the structural generator and the regime-aware temporal learner to fidelity?

\item[\textbf{Q5.}] \textbf{Temporal memory and adaptation.} How does event density affect the trade-off between temporal fidelity and adaptation under fading memory?
\end{enumerate}

For the experiments, we used a single-threaded C++20 implementation of \alg on an Intel Xeon Gold 6130 nodes with 96~GB of RAM and a 24-hour time limit.
The code and dataset links are available at~\url{https://gitlab.com/tgpublic/shadownet}.

\subsection{Algorithms and Datasets}
\alg denotes our streaming algorithm using preferential attachment.
We use $T_{\mathrm{cycle}}=168$, resolution of $R=168$, time window length of $\WindowLen=24$ hours, decay half-life of $\HalfLife=72$ hours, $\varepsilon=1$, and $\delta=10^{-6}$ if not stated otherwise.
We use five runs of \alg with fixed public release schedules, including empty windows, and analytic Gaussian calibration \eqref{eq:analytic-gaussian}.

\noindent
\textbf{Baselines.}
We use the following temporal network generators:
\begin{itemize}
\item \textbf{TIGGER}~\cite{gupta2022tigger} is a deep learning-based generative model for temporal interaction networks that uses neural temporal point processes and autoregressive architectures to learn the dynamics of edge formation over time.
\item \textbf{MTM}~\cite{liu2023using} is a generative approach that models the arrival of new events as stochastic transitions between temporal motifs to create synthetic temporal networks.
\end{itemize}
As the temporal baselines do not provide differential privacy, we additionally adapt state-of-the-art \emph{static} DP graph generators to the temporal setting.
Specifically, we consider:
\begin{itemize}
\item \textbf{PrivDPR-T}, an adaptation of the node-level differentially private graph synthesis framework PrivDPR~\cite{privdpr};
\item \textbf{PrivGraph-T}, adapted from the static DP graph generator PrivGraph~\cite{yuan2023privgraph};
\item \textbf{TmF-T}, adapted from the linear-time DP graph publication method TmF~\cite{nguyen2015differentially}.
\end{itemize}

For each method, we use the parameter settings recommended by the original authors. To adapt static DP graph generators to temporal streams, we partition the input into $\WindowCount$ non-overlapping, equal-duration windows and process each window independently.
We report the archived baseline results for utility comparison only. The privacy guarantees of the static methods do not automatically extend to their temporal adaptations.
We set the window length to 24 hours.
TmF-T and PrivGraph-T publish node-identified window graphs, while \alg generates its own synthetic node population.

\noindent
\textbf{Datasets.}
We use four real-world network datasets from various domains.
\Cref{table:datasets_stats2} gives an overview of the network statistics and \Cref{appendix:datasets} details.
We consider all datasets as undirected.
\begin{table}\centering
\caption{Statistics of the datasets. $\UniqueTimeCount=|\{t\mid (u,v,t)\in S\}|$ denotes the number of unique time stamps.}
\label{table:datasets_stats2}
\resizebox{1\linewidth}{!}{ \renewcommand{\arraystretch}{1} \begin{tabular}{lrrrrcr}\toprule
		\textbf{Dataset}     & $|\VertexSet|$ & $|S|$ & $\UniqueTimeCount$& \textbf{Span} & \textbf{Domain} & \textbf{Ref.} \\\midrule
		\emph{CollegeMsg}     & 1.9K & 59.8K & 58.9K & 194 days &     social &\cite{panzarasa2009patterns} \\
		\emph{WikiTalk}       & 1.1M & 7.8M & 7.4M & 6 years &   co-op    &\cite{leskovec2010governance} \\
		\emph{StackOverflow}  & 2.6M & 63M & 52M & 8 years & question &\cite{paranjape2017motifs} \\
		\emph{Reddit}         & 8.9M & 646M & 125M & 10 years &    social  &\cite{hessel2016science} \\
		\bottomrule
	\end{tabular}
}
\end{table}

\subsection{Results}
\begin{table*}[t]
\centering
\caption{Fidelity in the four-dataset benchmark. Results are averaged over five runs.
Panel (a) reports structure and scale. Panel (b) reports timing.
Nodes, Events, and Burst are ratios with optimum $1$.
Lower KS and higher correlation indicate better fidelity. Bold marks the best values per dataset.
TIGGER uses an ordinal index, so timing metrics are unavailable.
\Cref{app:metrics} defines the metrics.}
\label{tab:rq1-fidelity}
\scriptsize
\setlength{\tabcolsep}{2pt}
\begin{minipage}[t]{.485\linewidth}
\centering
\textbf{(a) Structural and scale}\\[2pt]
\begin{tabular*}{\linewidth}{@{\extracolsep{\fill}}llrrrr@{}}
\toprule
Dataset & Method & Degree KS & Mult. KS & Nodes & Events \\
\midrule
\multirow{6}{*}{\emph{CollegeMsg}}
 & MTM & 0.209 & 0.199 & 0.950 & 1.087 \\
 & TIGGER & \textbf{0.095} & \textbf{0.155} & 0.521 & \textbf{0.999} \\
 & PrivDPR-T & 0.957 & 0.526 & \textbf{1.000} & 5.993 \\
 & PrivGraph-T & 0.270 & 0.617 & 0.989 & 0.267 \\
 & TmF-T & 0.528 & 0.615 & \textbf{1.000} & 0.433 \\
 & \alg & 0.239 & 0.452 & 1.359 & \textbf{1.001} \\
\midrule
\multirow{3}{*}{\emph{WikiTalk}}
 & MTM & 0.363 & \textbf{0.295} & 0.749 & 0.821 \\
 & TmF-T & 0.701 & 0.312 & \textbf{0.999} & 0.512 \\
 & \alg & \textbf{0.214} & 0.299 & 1.002 & \textbf{1.000} \\
\midrule
\multirow{3}{*}{\emph{StackOverflow}}
 & MTM & \textbf{0.228} & \textbf{0.166} & 0.987 & 0.826 \\
 & TmF-T & 0.646 & 0.366 & \textbf{1.000} & 0.475 \\
 & \alg & 0.243 & 0.359 & \textbf{1.000} & \textbf{1.000} \\
\midrule
\multirow{2}{*}{\emph{Reddit}}
 & TmF-T & 0.815 & 0.214 & \textbf{1.000} & 0.755 \\
 & \alg & \textbf{0.187} & \textbf{0.210} & \textbf{1.000} & \textbf{1.000} \\
\bottomrule
\end{tabular*}
\end{minipage}\hfill
\begin{minipage}[t]{.485\linewidth}
\centering
\textbf{(b) Temporal}\\[2pt]
\begin{tabular*}{\linewidth}{@{\extracolsep{\fill}}llrrrr@{}}
\toprule
Dataset & Method & IET KS & Hourly & Weekly & Burst \\
\midrule
\multirow{6}{*}{\emph{CollegeMsg}}
 & MTM & 0.064 & \textbf{0.992} & \textbf{0.985} & \textbf{1.005} \\
 & TIGGER & --- & --- & --- & --- \\
 & PrivDPR-T & 0.166 & -0.017 & 0.023 & 0.980 \\
 & PrivGraph-T & 0.532 & -0.051 & -0.026 & 0.527 \\
 & TmF-T & 0.405 & 0.002 & 0.242 & 0.756 \\
 & \alg & \textbf{0.0440} & 0.990 & 0.982 & 1.021 \\
\midrule
\multirow{3}{*}{\emph{WikiTalk}}
 & MTM & 0.078 & 0.999 & 0.997 & \textbf{0.989} \\
 & TmF-T & 0.237 & -0.035 & 0.259 & 0.977 \\
 & \alg & \textbf{0.0083} & \textbf{1.000} & \textbf{1.000} & 0.956 \\
\midrule
\multirow{3}{*}{\emph{StackOverflow}}
 & MTM & 0.066 & 0.999 & 0.999 & 0.913 \\
 & TmF-T & 0.330 & -0.138 & -0.024 & 0.461 \\
 & \alg & \textbf{0.0009} & \textbf{1.000} & \textbf{1.000} & \textbf{0.998} \\
\midrule
\multirow{2}{*}{\emph{Reddit}}
 & TmF-T & 0.807 & 0.004 & 0.258 & 0.998 \\
 & \alg & \textbf{0.0011} & \textbf{1.000} & \textbf{1.000} & \textbf{0.999} \\
\bottomrule
\end{tabular*}
\end{minipage}
\end{table*}

\textbf{Q1: Statistical fidelity and systems realism.}
Table~\ref{tab:rq1-fidelity} summarizes the fidelity results. On
\emph{WikiTalk}, \emph{StackOverflow}, and \emph{Reddit}, \alg closely reproduces network
size, node and event counts, daily and weekly
activity patterns, and burstiness.
Its degree and edge-multiplicity distributions are less exact. Relative to TmF-T, \alg has lower Degree KS on both of the largest streams.
\emph{CollegeMsg} exposes the main limitation of the approach. \alg
still preserves event volume and temporal behavior well, but
overestimates the number of nodes by $35.9\%$ because the comparatively
small per-window birth counts are more affected by DP noise. This
population error is small on the larger datasets, where the released
counts are large relative to the noise.

The baselines preserve narrower subsets of the evaluated properties.
The non-private methods sometimes achieve better structural scores,
but exhibit scale mismatches on some streams.
The window-based private methods often preserve node counts while
substantially distorting event volume or temporal structure.

\begin{table*}[t]
	\centering
    \caption{Running times and peak memory usage (mean $\pm$ sample SD over five runs). OOM denotes out of memory and OOT denotes exceeding the 24-hour time limit.}
	\label{tab:efficiency}
	\setlength{\tabcolsep}{6pt}
	\resizebox{0.8\linewidth}{!}{
		\begin{tabular}{lrrrrrrrr}
			\toprule
			& \multicolumn{2}{c}{\emph{CollegeMsg}}
			& \multicolumn{2}{c}{\emph{WikiTalk}}
			& \multicolumn{2}{c}{\emph{StackOverflow}}
			& \multicolumn{2}{c}{\emph{Reddit}} \\\cmidrule(lr){2-3}\cmidrule(lr){4-5}\cmidrule(lr){6-7}\cmidrule(lr){8-9}
			\textbf{Method}
			& \textbf{Time} (s) & \textbf{Mem}.~(GiB)
			& \textbf{Time} (s) & \textbf{Mem}.~(GiB)
			& \textbf{Time} (s) & \textbf{Mem}.~(GiB)
			& \textbf{Time} (s) & \textbf{Mem}.~(GiB) \\
			\midrule
			MTM    & {1.69} $\pm$ 0.000 & {0.02} $\pm$ 0.0 & 818.21 $\pm$ 5.3 & 2.09 $\pm$ 0.0 & 24753.58 $\pm$ 111.7 & 17.93 $\pm$ 0.3  & \multicolumn{2}{c}{OOT} \\
			TIGGER & 64979.67 $\pm$ 101.0 &  27.96 $\pm$ 0.1 & \multicolumn{2}{c}{OOM} & \multicolumn{2}{c}{OOM} &  \multicolumn{2}{c}{OOM} \\
			PrivDPR-T & 1281.1 $\pm$ 11.02 & 2.89 $\pm$ 0.1 & \multicolumn{2}{c}{OOM} & \multicolumn{2}{c}{OOM} & \multicolumn{2}{c}{OOM} \\
			PrivGraph-T  & 13.37 $\pm$ 0.600 & 0.22 $\pm$ 0.0 & \multicolumn{2}{c}{OOM} & \multicolumn{2}{c}{OOM} &  \multicolumn{2}{c}{OOM} \\
			TmF-T & {0.24} $\pm$ 0.000 & {0.06} $\pm$ 0.0 & {33.19} $\pm$ 1.4 & {0.19} $\pm$ 0.0  & {761.25} $\pm$ 11.20 & 3.28 $\pm$ 1.2 & {9343.11} $\pm$ 220.1 & 7.48 $\pm$ 2.2\\\midrule
            \alg & 0.015 $\pm$ 0.000 & 0.011 $\pm$ 0.0 & 2.56 $\pm$ 0.0 & 0.040 $\pm$ 0.0 & 27.47 $\pm$ 0.330 & 0.069 $\pm$ 0.0 & 431.12 $\pm$ 21.06 & 0.24 $\pm$ 0.0 \\
			\bottomrule
	\end{tabular}}
\end{table*}

\begin{figure*}[t]
\centering
\includegraphics[width=\linewidth]{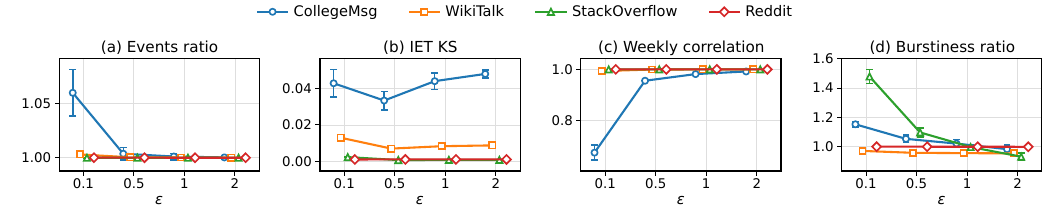}
\caption{Utility across $\DPEps$ settings (mean $\pm$ one SD over five runs).}
\label{fig:effect_epsilon}
\end{figure*}

\begin{figure*}[t]
\centering
\includegraphics[width=\linewidth]{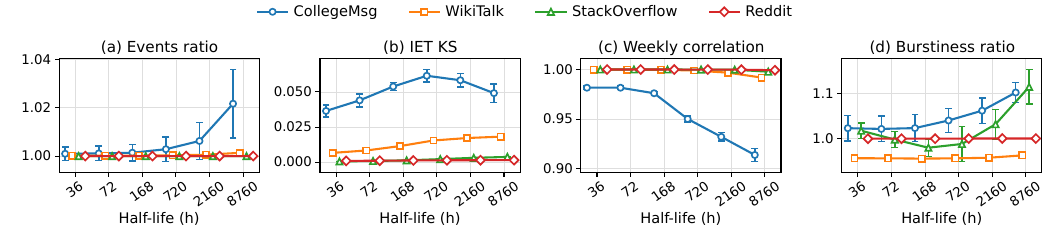}
\caption{Effect of the half-life $\HalfLife$ (mean $\pm$ one SD over five runs).}
\label{fig:effect_decay_hours}
\end{figure*}

\Cref{sec:temporal-motifs} further shows that this fidelity
does not extend to temporal triadic closure, which remains a limitation, as expected, for
the motif-agnostic preferential attachment generator.

\begin{figure*}[t]
\centering
\includegraphics[width=\linewidth]{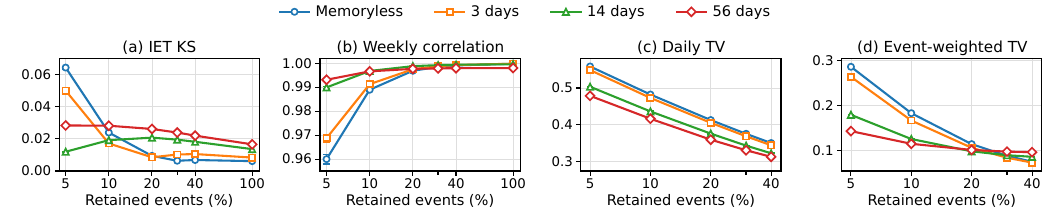}
\caption{Temporal memory on WikiTalk. Panels (a,b) use retained events and (c,d) use held-out events. Bars give pointwise 95\% $t$ intervals across ten thinnings with five paired runs each. The full stream has five runs and no holdout.}
\Description{Four curves per panel compare memory settings as retention increases. The lowest inter-event KS shifts from 14 days to 3 days to memoryless. The 56-day half-life has the lowest daily TV throughout.}
\label{fig:memory}
\end{figure*}

\begin{figure}[t]
\centering
\includegraphics[width=\linewidth]{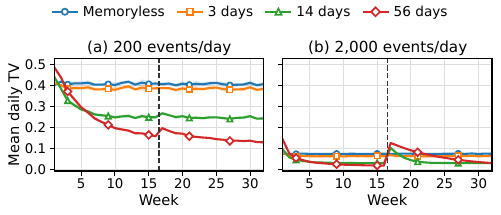}
\caption{Weekly means of daily TV at fixed volume. The dashed line marks the six-hour shift after week 16. Shaded bands show pointwise 95\% $t$ intervals across independent input means.}
\Description{Two line charts compare memoryless release and three half-lives at 200 and 2,000 events per day. The lowest mean error after the shift occurs with a 56-day half-life at 200 events per day and a 14-day half-life at 2,000 events per day.}
\label{fig:schedule-shift}
\end{figure}

\smallskip
\textbf{Q2.~Parameter sensitivity.}
We vary the privacy parameters and half-life on all four datasets and the release-window length and temporal resolution on \emph{CollegeMsg}.

\emph{Privacy parameters.}
On each dataset, all metrics vary more across the tested $\DPEps$ settings than across the $\DPDel$ settings (\Cref{fig:effect_epsilon,fig:effect_delta}).

\emph{Release-window length.}
\Cref{tab:tick-sensitivity} reports the release-window sweep. Short windows contain less signal per
release and are therefore more vulnerable to DP noise. For example,
on \emph{CollegeMsg}, $\WindowLen=1$ hour overestimates the number of
events by approximately $1.8\times$ and the number of nodes by
$16.5\times$. Most of this instability disappears at
$\WindowLen=12$--$24$ hours. With $\WindowLen=24$ hours, event volume
is nearly exact and weekly correlation reaches $0.982$.
Longer windows reduce the \emph{CollegeMsg} population error further
but increase release latency; we use $\WindowLen=24$ hours as the default.

\emph{Half-life.}
\Cref{fig:effect_decay_hours} varies
$\HalfLife \in \{36,72,168,720,2160,8760\}$ hours. Larger values retain
historical activity for longer, but increase the sensitivity of the
fading accumulator and slow adaptation to recent changes. Weekly correlation
decreases from $0.982$ at 72 hours to $0.914$ at 8,760 hours on
\emph{CollegeMsg}. On \emph{WikiTalk}, \emph{StackOverflow} and \emph{Reddit}, mean weekly correlation stays above $0.99$ across all three sweeps. We use $\HalfLife=72h$, corresponding
to three release windows, to preserve cross-window context without
excessive sensitivity or stale-state influence.\looseness=-1

\emph{Temporal resolution.}
Finally, we vary $R\in\{28,42,56,84,168\}$ while fixing
$T_{\mathrm{cycle}}=168$. The weekly resolution $R=168$ gives the highest weekly correlation and lowest IET KS among the tested settings (\Cref{app:varR}).

\smallskip
\textbf{Q3. Scalability.}
\Cref{tab:efficiency} reports runtime and peak memory usage across all datasets. On \emph{Reddit}, \alg processes 646M events in 7.2 minutes on average, with mean peak memory of 0.24\,GiB.
Mean throughput on this stream is 1.50 million input events per second.
\alg streams the data in a single pass without retaining the event history.

\smallskip
\textbf{Q4.~Ablation.}
We ablate two design choices: the structural generator and the regime-aware temporal learner. First, we compare \alg{} with \alger{}, an Erd\H{o}s--R\'enyi variant using the same private learner. With identical releases in each pair, PA yields lower Degree KS on WikiTalk ($0.214$ vs.\ $0.577$), while ER performs better on CollegeMsg and the controlled stream. PA yields lower edge-multiplicity KS on both real streams. Scale and timing remain nearly unchanged (\Cref{tab:ablation_pa_er}).

Second, we compare \alg{} with a volume+birth-only variant that uses the same noised volume $\tilde{\VolCount}_k$ and birth count $\tilde{\BirthCount}_k$, but ignores the regime accumulator and assigns timestamps uniformly within each release window. Weekly correlation falls from $0.982$ to $0.328$ on \emph{CollegeMsg} and from nearly one to $0.261$ on \emph{WikiTalk} (\Cref{tab:ablation_volume_birth}).

\smallskip
\textbf{Q5.~Temporal memory and adaptation.}
\emph{Temporal sparsity.}
We retain random subsets of WikiTalk events and compare memoryless release with half-lives of 3, 14 and 56 days at the same privacy target (\Cref{fig:memory,app:matched-memory}).
At $5\%$ retention, 14 days gives the lowest mean IET KS ($0.01197$ vs.\ $0.06435$ for memoryless). Three days performs best at $10\%$ and $20\%$, and memoryless at $30\%$, $40\%$ and $100\%$. At $5\%$ retention, the 56-day half-life gives the highest weekly correlation ($0.993$ vs.\ $0.960$ for memoryless). It also minimizes mean daily total variation (TV) against held-out hourly profiles at all five thinning levels. When days are weighted by held-out event count, the best half-life falls from 56 days at $5\%$ retention to 3 days at $40\%$.

\emph{Schedule changes.}
We shift activity by six hours after week 16 while keeping daily volume fixed (\Cref{fig:schedule-shift,app:schedule-shift}). At 200 events per day, the 56-day half-life gives the lowest mean TV over the 16 weeks after the shift ($0.1533$). At 2,000 events per day, its TV rises from $0.019$ in week 16 to $0.128$ in week 17. By week 20, TV is $0.092$ for 56 days and $0.045$ for 14 days. The 14-day setting recovers faster and has the lowest post-shift mean ($0.0422$ vs.\ $0.0668$ for 56 days).

\section{Conclusion and Future Work}
We introduced \alg, a streaming framework for differentially private
temporal network generation. \alg provides a horizon-independent
continual-release guarantee for the full countably infinite transcript
via a uniform finite-prefix bound.
Across four evaluated streams, \alg{} preserves aggregate temporal properties at scale, with first-order structural fidelity depending on the public prior.
Longer memory improved hourly profiles on thinned WikiTalk streams but slowed adaptation after a schedule shift at high volume.

Future work could incorporate richer public generators, stronger privacy units,
and adaptive decay or release granularity under concept drift.

\appendix
\crefalias{section}{appendix}
\crefalias{subsection}{appendix}
\renewcommand{\theHtheorem}{\thesection.\arabic{theorem}}

\begin{algorithm}[ht]
	\caption{\alg: Main Streaming Pipeline}
	\label{alg:main}
	\KwIn{Raw event stream $S$, window duration $\WindowLen$, noise scale $\NoiseScale$, decay factor $\DecayFactor = \Exp{-\DecayRate\WindowLen}$}
	\KwOut{Synthetic shadow stream $\tilde{S}$}

	\textbf{Initialize:} $\nVec_0 \gets \ZeroVec \in \RealSet^\RegimeCount$, \;
	$\Vseen \gets \emptyset$, $\Vsyn \gets \emptyset$, $k \gets 1$\;

	\ForEach{window $w_k = [(k-1)\WindowLen, \, k\WindowLen)$}{
		$S_k \gets \{(u,v,t) \in S : t \in w_k\}$\tcp*[r]{Collect events in window. This line is presentational; practically the implementation updates the
			window-local counters online as events arrive and never stores $S_k$.}

		\BlankLine
		\tcc{Private Learner (trusted)}
		$(\tilde{\ThetaVec}_k, \, \nVec_k, \, \Vseen) \gets
		\textsc{PrivateLearner}(S_k, \, \nVec_{k-1}, \, \Vseen, \, \DecayFactor, \, \NoiseScale)$\;

		\BlankLine
		\tcc{Public Generator (untrusted)}
		$(\tilde{S}_k, \, \Vsyn) \gets
		\textsc{PublicGenerator}(\tilde{\ThetaVec}_k, \, \Vsyn, \, w_k)$\;

		Emit $\tilde{S}_k$ to shadow stream $\tilde{S}$\;
		$k \gets k + 1$\;
	}
\end{algorithm}
\begin{algorithm}[ht]
	\caption{Private Learner}
	\label{alg:private-learner}
	\KwIn{Window events $S_k$, previous state $\nVec_{k-1}$, seen nodes $\Vseen$, decay $\DecayFactor$, noise scale $\NoiseScale$}
	\KwOut{Sanitized snapshot $\tilde{\ThetaVec}_k$, updated state $\nVec_k$ and $\Vseen$}

	\tcc{Phase 1: Compute window-local statistics}
	$\xVec_k \gets \ZeroVec \in \RealSet^\RegimeCount$\tcp*[r]{Regime histogram}
	\ForEach{$(u, v, t) \in S_k$}{
		$r \gets \RegimeMap(t)$\tcp*[r]{Map timestamp to regime via Eq.~(2)}
		$(\xVec_k)_r \gets (\xVec_k)_r + 1$\;
	}
	$\VolCount_k \gets |S_k|$\tcp*[r]{Total edge count}

	$\BirthCount_k \gets \left|\left\{u : u \in \text{endpoints}(S_k), \; u \notin \Vseen\right\}\right|$\tcp*[r]{Birth count}

	$\Vseen \gets \Vseen \cup \text{endpoints}(S_k)$\;

	\BlankLine
	\tcc{Phase 2: Fading-memory update}
	$\nVec_k \gets \DecayFactor \, \nVec_{k-1} + \xVec_k$\tcp*[r]{Geometric decay of history}

	\BlankLine
	\tcc{Phase 3: DP sanitization via Gaussian mechanism}
	$\tilde{\nVec}_k \gets \nVec_k + \ZVec$, where $\ZVec \sim \NormalDist(\ZeroVec, \NoiseScale^2 \IdentityMat_\RegimeCount)$\;
	$\tilde{\BirthCount}_k
	\gets \max\{0,\BirthCount_k + Z_\BirthCount\}$,
	where $Z_\BirthCount \sim \NormalDist(0,\NoiseScale^2)$\;

	$\tilde{\VolCount}_k
	\gets \max\{0,\VolCount_k + Z_\VolCount\}$,
	where $Z_\VolCount \sim \NormalDist(0,\NoiseScale^2)$\;
		$\tilde{\ThetaVec}_k \gets [\tilde{\nVec}_k, \, \tilde{\BirthCount}_k, \, \tilde{\VolCount}_k]$\;

	\Return $(\tilde{\ThetaVec}_k, \, \nVec_k, \, \Vseen)$\;
\end{algorithm}

\begin{algorithm}[ht]
	\caption{Public Generator}
	\label{alg:public-generator}
	\KwIn{Sanitized snapshot $\tilde{\ThetaVec}_k = [\tilde{\nVec}_k, \tilde{\BirthCount}_k, \tilde{\VolCount}_k]$, synthetic population $\Vsyn$, window $w_k$}
	\KwOut{Synthetic events $\tilde{S}_k$, updated population $\Vsyn$}

	\tcc{Phase 1: Population growth}
	$\Births \gets \max(0, \text{round}(\tilde{\BirthCount}_k))$\tcp*[r]{Number of new synthetic nodes}
	$\Vnew \gets \{\tilde{v}_1, \ldots, \tilde{v}_{\Births}\}$\tcp*[r]{Create $\Births$ new synthetic identities}
	$\Vsyn \gets \Vsyn \cup \Vnew$\;
	Initialize structural model weights for nodes in $\Vnew$\;

	\BlankLine
	\tcc{Phase 2: Volume and temporal allocation}
	$M \gets \max(0, \text{round}(\tilde{\VolCount}_k))$\tcp*[r]{Total synthetic edges for window}

	$A_k \gets
	\{r \in \{1,\ldots,\RegimeCount\} :
	w_k \cap \RegimeMap^{-1}(r) \neq \emptyset\}$
	\tcp*[r]{Regimes intersecting $w_k$}

	$\pVec \gets
	\text{Normalize}\!\left(
	\{\max(0,\tilde{n}_{k,r})\}_{r\in A_k}
	\right)$
	\tcp*[r]{Uniform fallback if all active weights are zero}

	Allocate the $M$ edges across $r\in A_k$ proportionally to
	$\pVec$, obtaining integer counts $(M_r)_{r\in A_k}$ such that
	$\sum_{r\in A_k} M_r=M$\;

	\BlankLine
	\tcc{Phase 3: Edge synthesis}
	$\tilde{S}_k \gets$ empty event sequence\;
	$\BirthQueue \gets \text{Queue}(\Vnew)$\tcp*[r]{Birth queue for source priority}

	\ForEach{regime $r \in A_k$}{
		\For{$i = 1$ \KwTo $M_r$}{
			$\tilde{t} \gets \textsc{SampleTime}(w_k, r)$\tcp*[r]{Sample timestamp}

			$\tilde{u} \gets
			\begin{cases}
				\BirthQueue.\text{pop}() & \text{if } \BirthQueue \neq \emptyset\\
				\textsc{SampleSource}(\Vsyn) & \text{otherwise}
			\end{cases}$\;

			$\tilde{v} \gets \textsc{SampleTarget}(\Vsyn \setminus \{\tilde{u}\})$

			Append $\{(\tilde{u}, \tilde{v}, \tilde{t})\}$ to $\tilde{S}_k$\;
			Update structural model weights for $\tilde{u}, \tilde{v}$\;
		}
	}

	\Return $(\tilde{S}_k, \, \Vsyn)$\;
\end{algorithm}

\section{Omitted Proofs}

Before we give the proof of \Cref{thm:privacy} we introduce the following lemma.

\begin{lemma}
	\label{lem:prefix-sensitivity}
	Fix $\DecayFactor\in[0,1)$. For
	$\WindowCount\in\NatSet$, let
	\[
	Q_{\WindowCount}(S)
	=
	(\ThetaVec_1(S),\ldots,\ThetaVec_{\WindowCount}(S))
	\in \RealSet^{\WindowCount(\RegimeCount+2)}
	\]
	denote the un-noised release prefix, where
	$\ThetaVec_k=[\nVec_k,\BirthCount_k,\VolCount_k]$. Then, for every
	$\WindowCount$ and all neighboring streams $S\sim S'$,
	\[
	\|Q_{\WindowCount}(S)-Q_{\WindowCount}(S')\|_2^2
	\le
	\EffSens^2
	:=
	9+\frac{1}{1-\DecayFactor^2}.
	\]
	The bound is uniform in $\WindowCount$.
\end{lemma}

\begin{proof}
	Let $S$ and $S'$ be neighboring streams. Without loss of generality,
	assume that deleting one event occurrence
	$e^\star=(u^\star,v^\star,t^\star)$ from $S$ yields $S'$, while
	preserving the relative order of all remaining events. Let $k^\star$
	be the window containing $t^\star$, and let
	$r^\star=\RegimeMap(t^\star)$ be its regime. If
	$k^\star>\WindowCount$, then the prefix $Q_{\WindowCount}$ is identical
	on $S$ and $S'$, so the claim is immediate. Hence assume
	$k^\star\leq\WindowCount$.

	We bound the squared $\Ltwo$-difference of $Q_{\WindowCount}$
	component-wise. Since the regime accumulator, birth count, and volume
	count occupy disjoint coordinates of $Q_{\WindowCount}$, their squared
	contributions add.

	\paragraph{Volume.}
	For $k\neq k^\star$, the two streams contain the same events in
	window $w_k$, so $\VolCount_k(S)=\VolCount_k(S')$. In window
	$k^\star$, the streams differ by exactly one event, so
	\[
	|\VolCount_{k^\star}(S)-\VolCount_{k^\star}(S')|=1.
	\]
	Thus the total squared contribution of the volume coordinates is $1$.

	\paragraph{Fading-memory regime accumulator.}
	The per-window histograms satisfy
	$\xVec_k(S)=\xVec_k(S')$ for $k\neq k^\star$, while
	\[
	\xVec_{k^\star}(S)-\xVec_{k^\star}(S')
	=
	\mathbf{e}_{r^\star},
	\]
	where $\mathbf{e}_{r^\star}$ is the one-hot vector for regime
	$r^\star$. Unrolling the update
	\[
	\nVec_k=\DecayFactor\nVec_{k-1}+\xVec_k,
	\qquad
	\nVec_0=\ZeroVec,
	\]
	gives
	\[
	\nVec_k
	=
	\sum_{j=1}^{k}\DecayFactor^{k-j}\xVec_j .
	\]
	Therefore,
	\[
	\nVec_k(S)-\nVec_k(S')
	=
	\begin{cases}
		\DecayFactor^{k-k^\star}\mathbf{e}_{r^\star},
		& k\geq k^\star,\\
		\ZeroVec,
		& k<k^\star.
	\end{cases}
	\]
	The squared contribution over the prefix is
	\[
	\sum_{k=k^\star}^{\WindowCount}
	\|\nVec_k(S)-\nVec_k(S')\|_2^2
	=
	\sum_{j=0}^{\WindowCount-k^\star}\DecayFactor^{2j}
	\le
	\frac{1}{1-\DecayFactor^2}.
	\]
	This is the only step that requires $\DecayFactor<1$.
	At $\DecayFactor=0$ the term at lag zero is one and all later terms vanish, giving $\EffSens^2=10$.

	\paragraph{Birth counts.}
	Only the endpoints $u^\star$ and $v^\star$ can affect the birth-count
	sequence. For any node $z\notin\{u^\star,v^\star\}$, its
	first-appearance window is identical in $S$ and $S'$.

	For $z\in\{u^\star,v^\star\}$, let
	$a_z\in\NatSet\cup\{\infty\}$ denote the first-appearance window of
	$z$ in $S'$. If $a_z\le k^\star$, then adding $e^\star$ does not change
	the birth of $z$. If $a_z>k^\star$, then $z$ is born in window
	$k^\star$ under $S$, but in window $a_z$ under $S'$ if $a_z<\infty$.
	Thus the birth-count difference receives $+1$ at $k^\star$ and, if
	$a_z\le\WindowCount$, a compensating $-1$ at $a_z$.

	Aggregating both endpoints, the birth-count difference vector
	$\mathbf{d}\in\mathbb{Z}^{\WindowCount}$ satisfies
	$|d_{k^\star}|\le 2$, and the total absolute compensating mass placed
	on later coordinates is at most $2$. The squared norm is maximized when
	both endpoints contribute in the same two coordinates, giving
	\[
	\|\mathbf{d}\|_2^2
	\le
	2^2+2^2
	=
	8.
	\]

	Combining the three contributions yields
	\[
	\|Q_{\WindowCount}(S)-Q_{\WindowCount}(S')\|_2^2
	\le
	1+\frac{1}{1-\DecayFactor^2}+8
	=
	9+\frac{1}{1-\DecayFactor^2}.
	\]
	The bound is independent of $\WindowCount$, completing the proof.
\end{proof}

\textbf{From Uniform Prefix Privacy to the Infinite Transcript:}
For the formal extension, equip the space $\mathcal{Y}$ with
a $\sigma$-algebra $\mathcal{A}$. For $K\in\mathbb{N}$, let
$\mathcal{A}^{\otimes K}$ denote the $K$-fold product
$\sigma$-algebra on $\mathcal{Y}^K$, and let
$\mathcal{A}^{\otimes\mathbb{N}}$ denote the countable product
$\sigma$-algebra on $\mathcal{Y}^{\mathbb{N}}$.

The finite-prefix formulation in \Cref{def:dp-prefix} also yields
privacy for events that depend on infinitely many releases, including
tail events. We state the extension as a general result.

\begin{theorem}[Uniform prefix privacy implies infinite-transcript privacy]
\label{thm:prefix-to-infinite}
Let $(\mathcal{Y},\mathcal{A})$ be a measurable space, and let
\[
\Mech_\infty(S)=(Y_1,Y_2,\ldots)
\]
be the full transcript of a sequential randomized mechanism, viewed as
a random element of
$(\mathcal{Y}^{\mathbb{N}},\mathcal{A}^{\otimes\mathbb{N}})$.
For $K\in\mathbb{N}$, write
$\Mech_{\le K}(S)=(Y_1,\ldots,Y_K)$.
Suppose that, for every $K\in\mathbb{N}$, every pair of neighboring
inputs $S\sim S'$, and every
$\mathcal{O}\in\mathcal{A}^{\otimes K}$,
\[
\Pr[\Mech_{\le K}(S)\in\mathcal{O}]
\le
\Exp{\DPEps}\Pr[\Mech_{\le K}(S')\in\mathcal{O}]
+
\DPDel,
\]
where the same parameters $(\DPEps,\DPDel)$ are used for every $K$.
Then, for every
$\mathcal{O}\in\mathcal{A}^{\otimes\mathbb{N}}$,
\[
\Pr[\Mech_\infty(S)\in\mathcal{O}]
\le
\Exp{\DPEps}\Pr[\Mech_\infty(S')\in\mathcal{O}]
+
\DPDel.
\]
Hence the full countably infinite transcript is
$(\DPEps,\DPDel)$-DP. Conversely, differential privacy of the full
transcript implies the same guarantee for every finite prefix.
\end{theorem}

\begin{proof}
	Fix an arbitrary neighboring pair $S\sim S'$, and define probability
	measures $P$ and $Q$ on
	\[
	(\mathcal{Y}^{\mathbb{N}},
	\mathcal{A}^{\otimes\mathbb{N}})
	\]
	by
	\[
	P(A)=\Pr[\Mech_\infty(S)\in A],
	\qquad
	Q(A)=\Pr[\Mech_\infty(S')\in A].
	\]
Let $\pi_K:\mathcal{Y}^{\mathbb{N}}\to\mathcal{Y}^K$ be the projection
onto the first $K$ coordinates, and define
\[
\mathcal{F}_K
=
\{\pi_K^{-1}(\mathcal{O}):
\mathcal{O}\in\mathcal{A}^{\otimes K}\}.
\]
Then $\mathcal{F}_K\subseteq\mathcal{F}_{K+1}$ and
\[
\mathcal{F}
=
\sigma\!\left(\bigcup_{K=1}^{\infty}\mathcal{F}_K\right).
\]

Define
\[
\mathcal{C}
=
\left\{
A\in\mathcal{F}:
P(A)\le\Exp{\DPEps}Q(A)+\DPDel
\right\}.
\]
By continuity from below and continuity from above of the finite
measures $P$ and $Q$, $\mathcal{C}$ is closed under increasing and
decreasing sequential limits; hence it is a monotone class.

Every $A\in\mathcal{F}_K$ has the form
$A=\pi_K^{-1}(\mathcal{O})$ for some
$\mathcal{O}\in\mathcal{A}^{\otimes K}$. Since
$\Mech_{\le K}(S)$ comprises the first $K$ coordinates of
$\Mech_\infty(S)$,
\[
P(A)=\Pr[\Mech_{\le K}(S)\in\mathcal{O}],
\qquad
Q(A)=\Pr[\Mech_{\le K}(S')\in\mathcal{O}].
\]
The uniform finite-prefix privacy assumption therefore gives
\[
\bigcup_{K=1}^{\infty}\mathcal{F}_K
\subseteq
\mathcal{C}.
\]
Because the increasing union
$\bigcup_{K=1}^{\infty}\mathcal{F}_K$ is an algebra, the monotone class
theorem yields
\[
\mathcal{F}
=
\sigma\left(\bigcup_{K=1}^{\infty}\mathcal{F}_K\right)
\subseteq
\mathcal{C}.
\]
Thus
\[
P(A)\le\Exp{\DPEps}Q(A)+\DPDel
\qquad
\text{for every }A\in\mathcal{F}.
\]
Since the neighboring pair $S\sim S'$ was arbitrary, the full
transcript is $(\DPEps,\DPDel)$-DP.

Conversely, each finite prefix is a measurable projection of the full
transcript, so its privacy guarantee follows by post-processing.
\end{proof}

\begin{proof}[Proof of \Cref{thm:privacy}]
	Fix an arbitrary finite horizon $\WindowCount$.

	\paragraph{Step 1: the prefix transcript is one Gaussian mechanism.}
	The Private Learner's internal state is deterministic given the raw
	stream prefix: the fading-memory accumulator, seen-node set, birth
	count, and volume count are updated using raw quantities only. Noise is
	injected only into released copies of the state and is not fed back into
	the learner's internal state evolution. Hence the unclamped noisy prefix
	can be written as
	\[
	\bar{\Mech}_{\le\WindowCount}(S)
	=
	Q_{\WindowCount}(S)+\ZVec,
	\qquad
	\ZVec
	\sim
	\NormalDist(
	\ZeroVec,
	\NoiseScale^2\IdentityMat_{\WindowCount(\RegimeCount+2)}
	),
	\]
	where $\ZVec$ is independent of $S$.

	Thus the entire length-$\WindowCount$ transcript is a single Gaussian
	mechanism applied to the vector-valued query $Q_{\WindowCount}$. No
	composition over windows and no per-window privacy-budget splitting are
	required.

	\paragraph{Step 2: uniform sensitivity.}
	By \Cref{lem:prefix-sensitivity},
	\[
	\sup_{S\sim S'}
	\|Q_{\WindowCount}(S)-Q_{\WindowCount}(S')\|_2
	\le
	\EffSens,
	\]
	where $\EffSens$ is independent of $\WindowCount$.

	\paragraph{Step 3: Analytic Gaussian mechanism.}
	Since $Q_{\WindowCount}$ has $\ell_2$-sensitivity at most $\EffSens$
	for every $\WindowCount$, the analytic Gaussian mechanism of Balle
	and Wang~\cite[Theorem~8]{balle2018improving} implies that
	\eqref{eq:analytic-gaussian} suffices for $(\DPEps,\DPDel)$-DP of
	$\bar{\Mech}_{\le\WindowCount}$ at the same noise scale for every finite prefix.

	\paragraph{Step 4: post-processing.}
	The actual released snapshot may apply deterministic post-processing,
	such as non-negativity clamping or rounding, to the noisy values. The
	Public Generator also depends only on the released sanitized snapshots
	and fresh randomness. Therefore, by post-processing invariance of
	differential privacy, the released prefix
	$(\tilde{\ThetaVec}_1,\ldots,\tilde{\ThetaVec}_{\WindowCount})$ and the
	synthetic stream generated from these $\WindowCount$ snapshots are both
	$(\DPEps,\DPDel)$-DP.

	\paragraph{Step 5: full countably infinite transcript.}
	Since the same $(\DPEps,\DPDel)$ guarantee holds uniformly for every
	finite prefix, \Cref{thm:prefix-to-infinite} implies that
	$\Mech_\infty$ is $(\DPEps,\DPDel)$-DP on
	$(\mathcal{Y}^{\mathbb{N}},\mathcal{A}^{\otimes\mathbb{N}})$.
	The complete synthetic batch sequence is a measurable randomized
	post-processing of this transcript and therefore inherits the same
	guarantee.

	Thus \alg satisfies $(\DPEps,\DPDel)$-event-level DP under continual
	release for every finite prefix and for the full countably infinite
	transcript.
\end{proof}

\begin{proof}[Proof of \Cref{thm:qual}]
	Let $Z \sim \NormalDist(0, \NoiseScale^2)$ be the noise added by
	the Private Learner, so that
	$\tilde{\VolCount}_k = \VolCount_k + Z$.
	The generator requests
	\[
	M_k = \max\{0,\round(\tilde{\VolCount}_k)\}
	= \max\{0,\round(\VolCount_k + Z)\}.
	\]
	Since $\VolCount_k \ge 0$, clamping to the nonnegative reals cannot
	increase the distance to $\VolCount_k$. Therefore,
	\begin{align}
		|M_k-\VolCount_k|
		&\le
		|\round(\VolCount_k+Z)-\VolCount_k| \\
		&\le
		|\round(\VolCount_k+Z)-(\VolCount_k+Z)|
		+|Z|.
	\end{align}
	For nearest-integer rounding,
	$|\round(y)-y|\le \tfrac{1}{2}$ for every $y\in\mathbb{R}$.
	Hence,
	\[
	|M_k-\VolCount_k|
	\le \frac{1}{2}+|Z|.
	\]
	Taking expectations and using
	$\ExpectSym[|Z|]=\NoiseScale\sqrt{2/\pi}$ gives
	\[
	\ExpectSym[|M_k-\VolCount_k|]
	\le
	\NoiseScale\sqrt{\frac{2}{\pi}}+\frac{1}{2},
	\]
	which proves the claim.
\end{proof}

\begin{proof}[Proof of \Cref{thm:amortized-complexity}]
	Each raw event is processed immediately upon arrival, without buffering
	the window contents, and performs $O(1)$ arithmetic (regime computation
	and counter increments) and $O(1)$ amortized hash-set operations,
	totaling $O(m)$. Each window is finalized once, and finalization applies one $\RegimeCount$-dimensional decay update
	and one $\RegimeCount$-dimensional snapshot release, costing $O(\RegimeCount)$ per window and $O(\WindowCount\RegimeCount)$ total. Hence
	$T_{\text{learn}}=O(m+\WindowCount\RegimeCount)$.

	In window $k$, regime segmentation and allocation cost $O(\RegimeCount)$.
	Each of $\Births_k$ births inserts a node into the maintained weighted sampler. As a sampler, we can use the exact dynamic discrete sampler EBUS~\cite{hafner2025exact}.
	EBUS supports weighted sampling in $O(1)$ expected time and weight updates/inserts in $O(1)$ amortized time. Thus births cost $O(\Births_k)$ total (amortized).
	Each of the $M_k$ edges performs $O(1)$ source selection, one weighted target draw, and a constant number of weight updates.
	Sampling $\tilde{v}$ from
	$\Vsyn\setminus\{\tilde{u}\}$ can be implemented by temporarily setting
	the sampler weight of $\tilde{u}$ to zero, performing one weighted draw,
	and then updating the weights of $\tilde{u}$ and $\tilde{v}$ to their
	post-edge values. This samples exactly from the preferential-attachment
	distribution restricted to $\Vsyn\setminus\{\tilde{u}\}$. Since this
	requires one weighted draw and a constant number of weight updates,
	each edge costs $O(1)$ expected/amortized time. Hence all $M_k$ edges
	cost $O(M_k)$ total.
	Summing over windows yields $T_{\text{gen}}=O(\WindowCount\RegimeCount+(M+\Births))$.

	The learner stores $O(\RegimeCount)$ regime state and the set of distinct raw nodes $O(|\Vseen|)$; since windows are not buffered, no
	per-window event storage is required. The
	generator stores per-node state over the synthetic population $O(V_{\max})$ (and $O(V_{\max})$ space for the sampler).
\end{proof}

\section{Multi-event Stream Adjacency}\label{appendix:multiadjacency}
Beyond single-event stream neighborhood (\Cref{def:neighborhood}),
we also consider $\EtaAdj$-event stream neighborhood, where two
streams may differ by up to $\EtaAdj$ edge-events in total.
Because \alg's single-event sensitivity bound is uniform over all
finite prefixes, the guarantee degrades gracefully under this stronger
notion.
\begin{theorem}[Multi-event adjacency for arbitrary finite prefixes]
	\label{thm:multiw}
	For $K \in \mathbb{N}$, let
	\[
	Q_K(S)=(\ThetaVec_1(S),\ldots,\ThetaVec_K(S))
	\]
	denote \alg's un-noised release prefix of length $K$.
	Assume that under single-event adjacency $S \sim S'$, the
	$\ell_2$-sensitivity of every finite prefix is uniformly bounded:
	\[
	\|Q_K(S)-Q_K(S')\|_2 \le \EffSens
	\qquad
	\text{for all } K \in \mathbb{N},
	\]
	where $\EffSens<\infty$ whenever the fading factor
	$\DecayFactor=\Exp{-\DecayRate\WindowLen}<1$.

	Define $\EtaAdj$-event adjacency such that two streams differ by at
	most $\EtaAdj$ edge-events in total. Then, for every finite prefix
	length $K \in \mathbb{N}$:
	\begin{enumerate}
		\item The $\ell_2$-sensitivity of $Q_K$ under $\EtaAdj$-event
		adjacency is bounded by
		\[
		\GroupSens(Q_K) \le \EtaAdj\,\EffSens .
		\]

		\item Consequently, the finite-prefix Gaussian mechanism
		\[
		\Mech_{\NoiseScale,\le K}(S)
		=
		Q_K(S)+\NormalDist(0,\NoiseScale^2 \IdentityMat)
		\]
		is $(\DPEps,\DPDel)$-DP under $\EtaAdj$-event adjacency
		when \eqref{eq:analytic-gaussian} holds with $\EtaAdj\EffSens$ in place of $\EffSens$ for $\DPEps>0$ and $0<\DPDel<1$. The guarantee extends to the infinite transcript by \Cref{thm:prefix-to-infinite}, since the bound is uniform over $K$.

		\item If the fixed-noise mechanism is
		calibrated to satisfy single-event $(\DPEps,\DPDel)$-DP for every
		$K$, then it satisfies $(\EtaAdj\DPEps,\DPDel_{\EtaAdj})$-DP under
		$\EtaAdj$-event adjacency for every $K$, with
		\[
		\DPDel_{\EtaAdj}
		=
		\DPDel
		\sum_{j=0}^{\EtaAdj-1} \Exp{j\DPEps}.
		\]
		This group-privacy bound is vacuous when $\DPDel_{\EtaAdj}\geq1$.
	\end{enumerate}
\end{theorem}

\begin{proof}[Proof of \Cref{thm:multiw}]
	Fix an arbitrary finite prefix length $K \in \mathbb{N}$.
	If two streams $S$ and $S'$ differ by at most $\EtaAdj$ edge-events,
	then their difference can be decomposed into a chain
	\[
	S=S^{(0)},S^{(1)},\ldots,S^{(m)}=S',
	\qquad m \le \EtaAdj,
	\]
	where each consecutive pair $S^{(i-1)} \sim S^{(i)}$ differs by one
	edge-event. By the triangle inequality and the uniform single-event
	prefix sensitivity bound,
	\begin{align*}
		\|Q_K(S)-Q_K(S')\|_2
		&\le \sum_{i=1}^{m} \|Q_K(S^{(i-1)})-Q_K(S^{(i)})\|_2 \\
		&\le m\,\EffSens \le \EtaAdj\,\EffSens .
	\end{align*}
	This proves the $\EtaAdj$-event sensitivity bound for the fixed
	prefix $K$.

	Calibrating the Gaussian mechanism with sensitivity
	$\EtaAdj\,\EffSens$ gives the stated guarantee. The bound and noise scale hold uniformly over $K$,
	so \Cref{thm:prefix-to-infinite} gives the infinite-transcript guarantee.

	The final statement is the standard group-privacy guarantee of
	differential privacy applied to groups of size at most $\EtaAdj$.
	Since $K$ was arbitrary, the claim holds for arbitrary finite
	release prefixes.
\end{proof}

\section{Additional Experiment Details}

\subsection{Dataset Details}\label{appendix:datasets}
\begin{itemize}
	\item \emph{CollegeMsg} captures private messages exchanged on an online social network at the University of California, Irvine~\cite{panzarasa2009patterns}. Each edge $(u, v, t)$ represents a private message sent from user $u$ to user $v$ at timestamp $t$.

	\item \emph{WikiTalk} records interactions among Wikipedia users editing each other's talk pages~\cite{leskovec2010governance}. An edge $(u, v, t)$ indicates that user $u$ edited user $v$'s talk page at time $t$.

	\item \emph{StackOverflow} is a temporal network of interactions on the StackOverflow platform~\cite{paranjape2017motifs}. An edge $(u, v, t)$ indicates that user $u$ interacted with content authored by user $v$ at time $t$.

	\item \emph{Reddit} is a temporal interaction network constructed from Reddit comments~\cite{hessel2016science}. An edge $(u, v, t)$ denotes that user $u$ commented on content of user $v$ at time $t$.
\end{itemize}

\subsection{Metric Definitions}\label{app:metrics}
Let $S_r$ and $S_s$ denote the real and synthetic \emph{event streams},
respectively, each consisting of time-stamped interactions between node
pairs, and let $V_r$ and $V_s$ be their sets of distinct nodes. All tables
use the metric names below; column headings abbreviate
\emph{Edge-multiplicity KS} as \emph{Edge-mult. KS}, and correlations as
\emph{corr.} Ratios are optimal at $1$, KS statistics are lower better,
and correlations are higher better.

\paragraph{Structural and Scale Metrics.}
\begin{itemize}
	\item \textbf{Degree KS}: Kolmogorov--Smirnov statistic between degree
	distributions,
	\[
	\KSstat = \sup_x \lvert \CDFsyn(x)-\CDFreal(x) \rvert,
	\]
	where $\CDFreal$ and $\CDFsyn$ are the empirical cumulative distribution
	functions of node degrees (counting incident event occurrences) in the aggregated real and synthetic graphs
	(lower is better).

	\item \textbf{Edge-multiplicity KS}: Kolmogorov--Smirnov statistic
	between the distributions of interaction counts per unique edge in the
	aggregated real and synthetic graphs (lower is better). Thus, an edge
	occurring $q$ times in an event stream contributes multiplicity $q$ to
	the corresponding empirical distribution.

	\item \textbf{Nodes ratio}: Ratio of the numbers of distinct nodes,
	$\lvert V_s\rvert/\lvert V_r\rvert$ (1.0 is optimal).

	\item \textbf{Events ratio}: Ratio of the total numbers of interactions,
	$\lvert S_s\rvert/\lvert S_r\rvert$ (1.0 is optimal).
\end{itemize}

\paragraph{Temporal Metrics.}
\begin{itemize}
	\item \textbf{IET KS}: Kolmogorov--Smirnov statistic between the real
	and synthetic inter-event-time distributions (lower is better). For \alg, we floor timestamps in both streams to whole seconds before computing gaps. Archived baselines use stored timestamps and their original time origin.

	\item \textbf{Hourly correlation}: Pearson correlation between the
	24-bin hour-of-day activity profiles of the real and synthetic streams,
	aggregated across weekdays (higher is better).

    \item \textbf{Weekly correlation}: Pearson correlation between the 168-bin hour-of-week activity profiles of the real and synthetic streams (higher is better).

	\item \textbf{Burstiness ratio}: Ratio $\BurstCoeff_s/\BurstCoeff_r$ of
	the synthetic and real burstiness coefficients, where
	\[
	\BurstCoeff =
	\frac{\IETStd-\IETMeanMu}{\IETStd+\IETMeanMu},
	\]
	and $\IETMeanMu$ and $\IETStd$ denote the mean and standard deviation
	of inter-event times~\cite{goh2008burstiness} (1.0 is optimal).
\end{itemize}

\begin{figure*}[t]
	\centering
	\includegraphics[width=\linewidth]{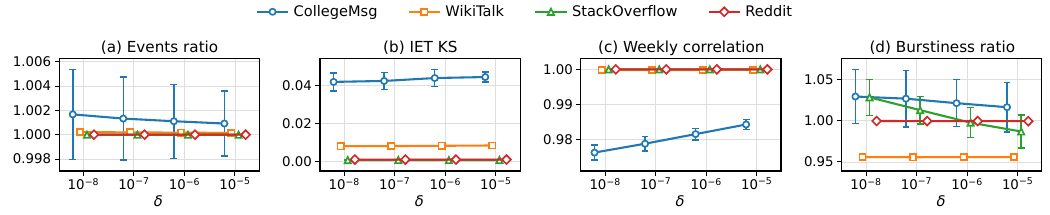}
\caption{Utility across $\DPDel$ settings on all four datasets (mean $\pm$ one SD over five runs).}
	\label{fig:effect_delta}
\end{figure*}

\begin{table*}[t]
	\centering
	\caption{Sensitivity to the release-window length $\tau$. All rows use
		\alg with $R=168$, $h_\ell=72$ hours, $\varepsilon=1$, and
        $\delta=10^{-6}$. Values are means over five runs on CollegeMsg.}
	\label{tab:tick-sensitivity}
	\scriptsize
	\setlength{\tabcolsep}{3.0pt}
	\begin{tabular}{llcccccccc}
		\toprule
		& & \multicolumn{4}{c}{Structural and scale}
		& \multicolumn{4}{c}{Temporal} \\
		\cmidrule(lr){3-6}\cmidrule(lr){7-10}
		\textbf{Dataset} & $\boldsymbol{\tau}$
		& \textbf{Degree KS} $\downarrow$
		& \textbf{Edge-mult. KS} $\downarrow$
		& \textbf{Nodes ratio}
		& \textbf{Events ratio}
		& \textbf{IET KS} $\downarrow$
		& \textbf{Hourly corr.} $\uparrow$
		& \textbf{Weekly corr.} $\uparrow$
		& \textbf{Burst ratio} \\
		\midrule
        \multirow{6}{*}{\emph{CollegeMsg}}
         & 1h & 0.425 & 0.601 & 16.469 & 1.817 & 0.059 & 0.973 & 0.884 & 0.929 \\
         & 6h & 0.345 & 0.499 & 2.734 & 1.032 & \textbf{0.032} & \textbf{0.992} & 0.980 & 1.023 \\
         & 12h & 0.274 & 0.485 & 1.838 & 1.005 & 0.036 & 0.988 & 0.980 & \textbf{1.007} \\
         & 24h & 0.239 & 0.452 & 1.359 & 1.001 & 0.044 & 0.990 & 0.982 & 1.021 \\
         & 36h & 0.214 & \textbf{0.441} & 1.207 & \textbf{1.000} & 0.045 & 0.990 & \textbf{0.983} & \textbf{0.993} \\
         & 72h & \textbf{0.172} & 0.463 & \textbf{1.070} & 1.001 & 0.051 & 0.990 & 0.981 & 0.896 \\
		\bottomrule
	\end{tabular}
\end{table*}

\begin{table*}[t]
	\centering
	\caption{Preferential attachment (PA) and uniform Erd\H{o}s--R\'enyi sampling (ER) use identical learner releases in each of five pairs per setting. The controlled stream has a smooth within-day profile and 2,000 events per day for 56 days. Each event joins two distinct nodes drawn uniformly from 5,000 candidates. Bold marks the best values in each pair, including ties.}
	\label{tab:ablation_pa_er}
	\scriptsize
	\setlength{\tabcolsep}{3.0pt}
	\resizebox{\textwidth}{!}{\begin{tabular}{llcccccccc}
			\toprule
			& & \multicolumn{4}{c}{Structural and scale}
			& \multicolumn{4}{c}{Temporal} \\
			\cmidrule(lr){3-6}\cmidrule(lr){7-10}
			\textbf{Dataset} & \textbf{Method}
			& \textbf{Degree KS} $\downarrow$
			& \textbf{Edge-mult. KS} $\downarrow$
			& \textbf{Nodes ratio}
			& \textbf{Events ratio}
			& \textbf{IET KS} $\downarrow$
			& \textbf{Hourly corr.} $\uparrow$
			& \textbf{Weekly corr.} $\uparrow$
			& \textbf{Burst ratio} \\
			\midrule
            \multirow{2}{*}{\emph{CollegeMsg}}
             & \alg (PA) & 0.239 & \textbf{0.452} & \textbf{1.359} & \textbf{1.001} & \textbf{0.044} & \textbf{0.990} & \textbf{0.982} & \textbf{1.021} \\
             & \alger & \textbf{0.179} & 0.590 & \textbf{1.359} & \textbf{1.001} & \textbf{0.044} & \textbf{0.990} & \textbf{0.982} & \textbf{1.021} \\
            \midrule
            \multirow{2}{*}{\emph{WikiTalk}}
             & \alg (PA) & \textbf{0.214} & \textbf{0.299} & \textbf{1.002} & \textbf{1.000} & \textbf{0.008} & \textbf{1.000} & \textbf{1.000} & \textbf{0.956} \\
             & \alger & 0.577 & 0.312 & \textbf{1.002} & \textbf{1.000} & \textbf{0.008} & \textbf{1.000} & \textbf{1.000} & \textbf{0.956} \\
            \midrule
            \multirow{2}{*}{\emph{Controlled}}
             & \alg (PA) & 0.488 & 0.0093 & \textbf{1.057} & \textbf{0.999} & \textbf{0.005} & \textbf{0.999} & \textbf{0.994} & 1.245 \\
             & \alger & \textbf{0.095} & \textbf{0.0004} & \textbf{1.057} & \textbf{0.999} & \textbf{0.005} & \textbf{0.999} & \textbf{0.994} & \textbf{1.236} \\
            \midrule
            \multirow{2}{*}{\emph{Controlled (no DP)}}
             & \alg (PA) & 0.468 & 0.0103 & \textbf{1.000} & \textbf{1.000} & \textbf{0.003} & \textbf{1.000} & \textbf{1.000} & \textbf{0.973} \\
             & \alger & \textbf{0.012} & \textbf{0.0001} & \textbf{1.000} & \textbf{1.000} & \textbf{0.003} & \textbf{1.000} & \textbf{1.000} & 0.971 \\
			\bottomrule
		\end{tabular}}
\end{table*}
\begin{table*}[t]
	\centering
	\caption{Ablation of the regime-aware temporal learner: full \alg vs. a
		volume-and-birth-only variant (V+B) that uses the same noised volume and
		birth counts but ignores the regime accumulator and samples timestamps
		uniformly within each release window. Both variants use the preferential
        attachment structural generator. Values are means over five paired runs.}
	\label{tab:ablation_volume_birth}
	\scriptsize
	\setlength{\tabcolsep}{3.0pt}
	\resizebox{\textwidth}{!}{\begin{tabular}{llcccccccc}
			\toprule
			& & \multicolumn{4}{c}{Structural and scale}
			& \multicolumn{4}{c}{Temporal} \\
			\cmidrule(lr){3-6}\cmidrule(lr){7-10}
			\textbf{Dataset} & \textbf{Method}
			& \textbf{Degree KS} $\downarrow$
			& \textbf{Edge-mult. KS} $\downarrow$
			& \textbf{Nodes ratio}
			& \textbf{Events ratio}
			& \textbf{IET KS} $\downarrow$
			& \textbf{Hourly corr.} $\uparrow$
			& \textbf{Weekly corr.} $\uparrow$
			& \textbf{Burst ratio} \\
			\midrule
            \multirow{2}{*}{\emph{CollegeMsg}}
             & \alg (full) & 0.239 & \textbf{0.452} & \textbf{1.359} & \textbf{1.001} & \textbf{0.044} & \textbf{0.990} & \textbf{0.982} & 1.021 \\
             & \alg (V+B) & \textbf{0.235} & 0.454 & \textbf{1.359} & \textbf{1.001} & 0.158 & 0.053 & 0.328 & \textbf{0.983} \\
            \midrule
            \multirow{2}{*}{\emph{WikiTalk}}
             & \alg (full) & \textbf{0.214} & 0.299 & \textbf{1.002} & \textbf{1.000} & \textbf{0.008} & \textbf{1.000} & \textbf{1.000} & \textbf{0.956} \\
             & \alg (V+B) & \textbf{0.214} & \textbf{0.298} & \textbf{1.002} & \textbf{1.000} & 0.027 & -0.024 & 0.261 & 0.952 \\
			\bottomrule
		\end{tabular}}
\end{table*}

\subsection{Temporal Triadic Closure Preservation}
\label{sec:temporal-motifs}
A temporal triangle consists of three events, one on each pair of three distinct nodes, spanning at most 24 hours~\cite{paranjape2017motifs,oettershagen2025decomposition}. We include tied timestamps and count repeated interactions separately. Across five runs, exact triangle counts for \alg average $6.26\%$ of the original counts on \emph{CollegeMsg} and $0.0047\%$ on \emph{WikiTalk}. The PA generator favors high-degree nodes but does not explicitly close triangles.

\begin{table*}[t]
	\centering
	\caption{Full structural and temporal fidelity results corresponding to
        Table~\ref{tab:rq1-fidelity}. Values are means $\pm$ sample standard deviations over the same runs.
        Metric definitions are given in Appendix~\ref{app:metrics}. TIGGER's
		temporal entries are not reported because its ordinal snapshot index is
		not comparable to the original continuous-time grid.}
	\label{tab:rq1-fidelity-full}
    \renewcommand{\arraystretch}{0.92}
	\scriptsize
	\setlength{\tabcolsep}{3.0pt}

	\textbf{(a) Structural and scale metrics}\\[2pt]
	\begin{tabular}{llcccc}
		\toprule
		\textbf{Dataset} & \textbf{Method}
		& \textbf{Degree KS} $\downarrow$
		& \textbf{Edge-mult. KS} $\downarrow$
		& \textbf{Nodes ratio}
		& \textbf{Events ratio} \\
		\midrule
		\multirow{6}{*}{\emph{CollegeMsg}}
		& MTM & $0.209 \pm 0.006$ & $0.199 \pm 0.004$ & $0.950 \pm 0.002$ & $1.087 \pm 0.005$ \\
		& TIGGER & $\mathbf{0.095} \pm 0.014$ & $\mathbf{0.155} \pm 0.003$ & $0.521 \pm 0.008$ & $\mathbf{0.999} \pm 0.000$ \\
		& PrivDPR-T & $0.957 \pm 0.001$ & $0.526 \pm 0.000$ & $\mathbf{1.000} \pm 0.000$ & $5.993 \pm 0.002$ \\
		& PrivGraph-T & $0.270 \pm 0.006$ & $0.617 \pm 0.001$ & $0.989 \pm 0.002$ & $0.267 \pm 0.004$ \\
		& TmF-T & $0.528 \pm 0.002$ & $0.615 \pm 0.001$ & $\mathbf{1.000} \pm 0.000$ & $0.433 \pm 0.001$ \\
		& \alg & $0.239 \pm 0.018$ & $0.452 \pm 0.012$ & $1.359 \pm 0.059$ & $\mathbf{1.001} \pm 0.003$ \\
		\midrule
		\multirow{3}{*}{\emph{WikiTalk}}
		& MTM & $0.363 \pm 0.001$ & $\mathbf{0.295} \pm 0.000$ & $0.749 \pm 0.000$ & $0.821 \pm 0.000$ \\
		& TmF-T & $0.701 \pm 0.000$ & $0.312 \pm 0.000$ & $\mathbf{0.999} \pm 0.000$ & $0.512 \pm 0.000$ \\
		& \alg & $\mathbf{0.214} \pm 0.001$ & $0.299 \pm 0.011$ & $1.002 \pm 0.001$ & $\mathbf{1.000} \pm 0.000$ \\
		\midrule
		\multirow{3}{*}{\emph{StackOverflow}}
		& MTM & $\mathbf{0.228} \pm 0.000$ & $\mathbf{0.166} \pm 0.000$ & $0.987 \pm 0.000$ & $0.826 \pm 0.000$ \\
		& TmF-T & $0.646 \pm 0.000$ & $0.366 \pm 0.000$ & $\mathbf{1.000} \pm 0.000$ & $0.475 \pm 0.000$ \\
		& \alg & $0.243 \pm 0.001$ & $0.359 \pm 0.003$ & $\mathbf{1.000} \pm 0.000$ & $\mathbf{1.000} \pm 0.000$ \\
		\midrule
		\multirow{2}{*}{\emph{Reddit}}
		& TmF-T & $0.815 \pm 0.000$ & $0.214 \pm 0.000$ & $\mathbf{1.000} \pm 0.000$ & $0.755 \pm 0.000$ \\
		& \alg & $\mathbf{0.187} \pm 0.000$ & $\mathbf{0.210} \pm 0.001$ & $\mathbf{1.000} \pm 0.000$ & $\mathbf{1.000} \pm 0.000$ \\
		\bottomrule
	\end{tabular}

	\vspace{4pt}
	\textbf{(b) Temporal metrics}\\[2pt]
	\begin{tabular}{llcccc}
		\toprule
		\textbf{Dataset} & \textbf{Method}
		& \textbf{IET KS} $\downarrow$
		& \textbf{Hourly corr.} $\uparrow$
		& \textbf{Weekly corr.} $\uparrow$
		& \textbf{Burst ratio} \\
		\midrule
		\multirow{6}{*}{\emph{CollegeMsg}}
		& MTM & $0.064 \pm 0.002$ & $\mathbf{0.992} \pm 0.001$ & $\mathbf{0.985} \pm 0.001$ & $\mathbf{1.005} \pm 0.001$ \\
		& TIGGER & --- & --- & --- & --- \\
		& PrivDPR-T & $0.166 \pm 0.000$ & $-0.017 \pm 0.238$ & $0.023 \pm 0.060$ & $0.980 \pm 0.000$ \\
		& PrivGraph-T & $0.532 \pm 0.006$ & $-0.051 \pm 0.203$ & $-0.026 \pm 0.056$ & $0.527 \pm 0.016$ \\
		& TmF-T & $0.405 \pm 0.001$ & $0.002 \pm 0.135$ & $0.242 \pm 0.015$ & $0.756 \pm 0.017$ \\
		& \alg & $\mathbf{0.0440} \pm 0.0046$ & $0.990 \pm 0.001$ & $0.982 \pm 0.002$ & $1.021 \pm 0.028$ \\
		\midrule
		\multirow{3}{*}{\emph{WikiTalk}}
		& MTM & $0.078 \pm 0.000$ & $0.999 \pm 0.000$ & $0.997 \pm 0.000$ & $\mathbf{0.989} \pm 0.000$ \\
		& TmF-T & $0.237 \pm 0.000$ & $-0.035 \pm 0.194$ & $0.259 \pm 0.007$ & $0.977 \pm 0.001$ \\
		& \alg & $\mathbf{0.0083} \pm 0.0001$ & $\mathbf{1.000} \pm 0.000$ & $\mathbf{1.000} \pm 0.000$ & $0.956 \pm 0.003$ \\
		\midrule
		\multirow{3}{*}{\emph{StackOverflow}}
		& MTM & $0.066 \pm 0.000$ & $0.999 \pm 0.000$ & $0.999 \pm 0.000$ & $0.913 \pm 0.008$ \\
		& TmF-T & $0.330 \pm 0.000$ & $-0.138 \pm 0.205$ & $-0.024 \pm 0.080$ & $0.461 \pm 0.002$ \\
		& \alg & $\mathbf{0.0009} \pm 0.0000$ & $\mathbf{1.000} \pm 0.000$ & $\mathbf{1.000} \pm 0.000$ & $\mathbf{0.998} \pm 0.018$ \\
		\midrule
		\multirow{2}{*}{\emph{Reddit}}
		& TmF-T & $0.807 \pm 0.000$ & $0.004 \pm 0.279$ & $0.258 \pm 0.001$ & $0.998 \pm 0.000$ \\
		& \alg & $\mathbf{0.0011} \pm 0.0000$ & $\mathbf{1.000} \pm 0.000$ & $\mathbf{1.000} \pm 0.000$ & $\mathbf{0.999} \pm 0.000$ \\
		\bottomrule
	\end{tabular}
\end{table*}

\subsection{Sensitivity to the Temporal Resolution}\label{app:varR}
We vary $R\in\{28,42,56,84,168\}$ while fixing $T_{\mathrm{cycle}}=168$ hours. On CollegeMsg, increasing the resolution from six-hour to hourly bins improves weekly correlation from $0.824$ to $0.982$ and reduces IET KS from $0.082$ to $0.044$ (\Cref{tab:regime-sensitivity}).

\begin{table*}[t]
	\centering
	\caption{Sensitivity to the resolution $R$.
	All rows use \alg with $\tau=24$ hours, $h_\ell=72$ hours,
	$\varepsilon=1$, and $\delta=10^{-6}$.  Values are means over five runs. }
	\label{tab:regime-sensitivity}
	\resizebox{0.8\textwidth}{!}{
	\begin{tabular}{llcccccccc}
		\toprule
		& & \multicolumn{4}{c}{Structural and scale}
		& \multicolumn{4}{c}{Temporal} \\
		\cmidrule(lr){3-6}\cmidrule(lr){7-10}
		\textbf{Dataset} & $\boldsymbol{R}$
		& \textbf{Degree KS} $\downarrow$
		& \textbf{Edge-mult. KS} $\downarrow$
		& \textbf{Nodes ratio}
		& \textbf{Events ratio}
		& \textbf{IET KS} $\downarrow$
		& \textbf{Hourly corr.} $\uparrow$
		& \textbf{Weekly corr.} $\uparrow$
		& \textbf{Burst ratio} \\
		\midrule
        \multirow{5}{*}{\emph{CollegeMsg}}
         & 28 & \textbf{0.215} & 0.459 & 1.304 & \textbf{1.000} & 0.082 & 0.838 & 0.824 & 1.017 \\
         & 42 & 0.228 & \textbf{0.444} & \textbf{1.291} & \textbf{1.000} & 0.071 & 0.889 & 0.877 & 1.004 \\
         & 56 & 0.230 & 0.452 & 1.332 & 1.001 & 0.064 & 0.949 & 0.938 & 1.027 \\
         & 84 & 0.231 & 0.459 & 1.357 & 0.999 & 0.054 & 0.973 & 0.960 & \textbf{1.002} \\
         & 168 & 0.239 & 0.452 & 1.359 & 1.001 & \textbf{0.044} & \textbf{0.990} & \textbf{0.982} & 1.021 \\
		\bottomrule
	\end{tabular}}
\end{table*}

\subsection{Utility under multi-event adjacency}\label{app:multi-event-utility}

	On WikiTalk, we recalibrate to $\EtaAdj\EffSens$ for $\EtaAdj\in\{1,10,100\}$ using the same $(1,10^{-6})$ target and three paired seeds. This protects changes of at most $\EtaAdj$ event occurrences in total. \Cref{tab:multi-event-utility} shows the degradation in both weekly correlation and synthetic population accuracy at $\EtaAdj=100$.

\begin{table}
	\centering
	\caption{Multi-event adjacency on WikiTalk. Means over three paired seeds at the same privacy target for each row.}
	\label{tab:multi-event-utility}
		\small
		\begin{tabular}{rrrrr}
			\toprule
			$\EtaAdj$ & Noise SD & Nodes ratio & IET KS (1\,s) & Weekly corr. \\
			\midrule
			1   & 14.45   & \textbf{1.0016} & \textbf{0.0083} & \textbf{0.9998} \\
			10  & 144.52  & 1.0333 & 0.0181 & 0.9916 \\
			100 & 1445.21 & 1.4336 & 0.1919 & 0.6549 \\
			\bottomrule
		\end{tabular}
\end{table}

\subsection{Temporal memory under thinning}\label{app:matched-memory}
	We assign each WikiTalk event an independent uniform draw on $[0,1]$ and retain events whose draw falls below the rate in \Cref{fig:memory}. We repeat this procedure ten times. Within each replicate, we pair five synthesis seeds across settings and retention levels and average over seeds first. The full stream uses five paired runs.

	All settings use PA, 2,321 daily windows including empty windows, and 168 weekly bins. At $(\varepsilon,\delta)=(1,10^{-6})$, joint noise SDs are $13.36$, $14.45$, $18.71$ and $29.84$ for memoryless release and half-lives of 3, 14 and 56 days, respectively.

	IET KS and weekly correlation use the retained input. On days with held-out events, we compute half the $\ell_1$ distance between synthetic and held-out hourly proportions, assigning loss 1 to empty outputs. We average equally over days or weight by held-out count. At $5\%$ retention, extending memory from 3 to 56 days reduces weighted TV from $0.264$ to $0.144$ but raises mean absolute daily volume error from $9.85$ to $19.42$ events.

\subsection{Schedule adaptation at fixed volume}\label{app:schedule-shift}

	We sample 32 weeks of activity from WikiTalk weekday profiles, shifting each profile cyclically by six hours in week 17. For each daily volume (200 or 2,000), we fix the endpoint sequence over 1,000 candidate nodes and sample hours from the current profile, then timestamps uniformly within hours. The learner uses 168 bins without access to the target profile. We score daily TV against that profile from day one, assigning loss $1$ to empty outputs.

	At each volume, we pair three synthesis seeds per input across memory settings. \Cref{fig:schedule-shift} averages over seeds first, then over ten independent timing realizations with separate seed blocks.

\newpage
\subsection{Window-level errors and participation}\label{app:window-errors}

	Across three runs at the default settings, the median ratio of synthetic to original daily active nodes on days with input events was $2.01$ on \emph{CollegeMsg} and $3.22$ on \emph{WikiTalk}. Hourly activity was less accurate on sparse days. Median TV between synthetic and original hourly proportions was $0.585$ and $0.675$, respectively, on days with 1--99 events, compared with $0.090$ and $0.027$ on days with at least 1,000 events. We assign TV $1$ to empty synthetic days.

\end{document}